%% file: main.tex
\documentclass[conference]{IEEEtran}

\ifCLASSINFOpdf

\else

\fi

\input{pkgs}

\input{cmds}
\begin{document}

\title{Unlearning Mimicry Attack: On the Limits of Black-Box Unlearning Verification}

\makeatletter
\newcommand{\linebreakand}{%
  \end{@IEEEauthorhalign}
  \hfill\mbox{}\par
  \vspace{0.6em}
  \mbox{}\hfill\begin{@IEEEauthorhalign}
}
\makeatother

\author{\IEEEauthorblockN{Seonhye Park}
	\IEEEauthorblockA{Department of Electrical and\\
Computer Engineering\\
		Sungkyunkwan University\\ qkrtjsgp08@skku.edu}
	\and
	\IEEEauthorblockN{Junehyung Kim}
	\IEEEauthorblockA{Department of Electrical and\\
Computer Engineering\\
		Sungkyunkwan University\\ kalpa093@g.skku.edu}
	\and
	\IEEEauthorblockN{Sanghak Oh}
	\IEEEauthorblockA{Department of Computer \\Science and Engineering\\
		Hanyang University\\ sanghak@hanyang.ac.kr}
    \linebreakand
    \IEEEauthorblockN{Sungjae Hwang}
	\IEEEauthorblockA{Department of Computer \\Science and Engineering\\Sungkyunkwan University\\  sungjaeh@skku.edu}
    \and	
    \IEEEauthorblockN{Hyoungshick Kim}
	\IEEEauthorblockA{Department of Electrical and\\
Computer Engineering\\
		Sungkyunkwan University\\ hyoung@skku.edu}
    }

\maketitle

\begin{abstract}
Machine unlearning promises to make a deployed model forget a user's records, but the procedure runs inside the provider's infrastructure, so the party requesting deletion can check only what the prediction API returns. The auditing methods proposed for unlearning read that behavior on the assumption that the provider ran the procedure it claims to have run, and we show what an audit is left with when it does not. We introduce the \emph{Unlearning Mimicry Attack} (\sysname), which lets a dishonest provider appear to unlearn without unlearning. \sysname leaves every parameter of the deployed model intact and intercepts queries on deleted records at inference time, answering them with the model's own predictions on held-out data it never trained on. The provider keeps the model it has, keeps the data it was asked to delete, and answers an audit as a retrained model would, at no training cost and with retain and test accuracy within 0.1 points of the original. Casting verification as a distinguishing game, we prove that a provider serving an independently retrained model to audit traffic is exactly indistinguishable from a compliant one under any readout and any query budget, and \sysname needs only to approximate that deployment. Across CIFAR-10, CIFAR-100, and TinyImageNet against seven unlearning baselines, the residual it leaves is comparable to the difference between two honestly retrained models, and no approximate unlearning method in our evaluation comes closer to a retrained model under the black-box tests. For auditors restricted to the prediction API, these tests therefore certify how a model answers rather than what it has forgotten. The attack transfers to language models, tracking the retrained baseline within 1.0 AUC-ROC points at unchanged perplexity.
\end{abstract}


%
\IEEEpeerreviewmaketitle
\input{sections/introduction}
\input{sections/background}
\input{sections/threat_model}
\input{sections/method}
\input{sections/theoretical_analysis}
\input{sections/evaluation_image}
\input{sections/evaluation_text}
\input{sections/discussion}
\input{sections/related_work}
\input{sections/conclusion}

\input{sections/ethical_consideration}
\bibliographystyle{IEEEtran}
\bibliography{reference}

\appendices
\input{sections/app_mib}
\input{sections/app_ruli}
\input{sections/app_reference_data}
\input{sections/app_proofs}
\input{sections/app_calibration}
\input{sections/implementation_details}
\input{sections/app_forget_size}
\input{sections/app_window_ablation}
\input{sections/app_text_adaptive}

\end{document}

%% file: pkgs.tex
\usepackage{amsmath,amsfonts}
        
\usepackage{amssymb,amsthm}
\usepackage{mathtools} 
\usepackage{bm}

\usepackage[T1]{fontenc}
\usepackage{textcomp}
\usepackage{xcolor}
\usepackage{soul}
\usepackage[normalem]{ulem}
\usepackage{enumitem}
\usepackage{xspace}
\usepackage{xstring}

\usepackage{graphicx}
\usepackage{caption}
\usepackage{subcaption}
\usepackage{tabularx}
\usepackage{array}
\usepackage{makecell}
\usepackage{mdwtab}
\usepackage{multirow}
\usepackage{multicol}
\usepackage{booktabs}
\usepackage{longtable}
\usepackage{diagbox}
\usepackage{rotating}
\usepackage{placeins}

\usepackage{tikz}
\usepackage[framemethod=tikz]{mdframed}
\usepackage{pict2e}
\usepackage{svg}

\usepackage{algorithmic}
\usepackage{listings}
\usepackage{minted}
\usepackage{comment}
\usepackage{blindtext}
\usepackage{wasysym}
\usepackage{circledtext}
\usepackage{pifont} 
\usepackage{scalerel}
\usepackage{minibox}
\usepackage{url}

\usepackage{algorithm}
\usepackage{algorithmic}

\usepackage{siunitx}

\usepackage{aliascnt}

\usepackage{tabularx}

\usepackage{cite}
\usepackage[numbers, sort&compress]{natbib}
\usepackage{hyperref}


%% file: cmds.tex
\newcommand{\etal}{\textit{et al}.\xspace}

\newcommand{\eg}{\textit{e}.\textit{g}.\xspace}
\newcommand{\sysname}{UMA\xspace}
\newcommand{\PP}[1]{
\vspace{2px}
\noindent{\bf \IfEndWith{#1}{.}{#1}{#1.}}
}

\newcommand{\aref}[1]{\hyperref[#1]{Appendix~\ref*{#1}}}

\hypersetup{hidelinks}

\definecolor{light-gray}{gray}{0.92}
\definecolor{lightlight-gray}{gray}{0.97}

\global\mdfdefinestyle{rtboxstyle}{%
linecolor=black,%
leftmargin=0cm,rightmargin=0cm,linewidth=0.4pt,
roundcorner=2, skipabove=0.5em, innerleftmargin=5pt, innerrightmargin=5pt,
skipbelow=0pt,backgroundcolor=lightlight-gray
}
\newcommand{\rtbox}[1]{\begin{mdframed}[style=rtboxstyle]{{#1}}\end{mdframed}}

\newcounter{observcntr}

\newcommand*{\observ}[1]{%
    \stepcounter{observcntr}%
    \begin{center}
    \vspace{2pt}
    \rtbox{
        \textbf{Takeaway~\arabic{observcntr}: }{#1}.
    }
    \vspace{2pt}
    \end{center}
}

\newcommand{\cmark}{\ding{51}}
\newcommand{\xmark}{\ding{55}}

\newcommand{\Dref}{\mathcal{D}_{\mathrm{ref}}}

\newtheorem{theorem}{Theorem}
\newaliascnt{proposition}{theorem}
\newtheorem{proposition}[proposition]{Proposition}
\aliascntresetthe{proposition}
\newaliascnt{lemma}{theorem}
\newtheorem{lemma}[lemma]{Lemma}
\aliascntresetthe{lemma}
\newaliascnt{corollary}{theorem}

\aliascntresetthe{corollary}

\newtheorem{definition}{Definition}
\newtheorem{assumption}{Assumption}
\newtheorem{remark}{Remark}

\newcommand{\Cspace}{\mathcal{C}}
\newcommand{\Oforge}[2]{\mathcal{O}_{#1,#2}}
\newcommand{\Opf}{\mathcal{O}_{\mathrm{pf}}}
\newcommand{\Ohont}{\mathcal{O}_{\mathrm{hon}}'}
\newcommand{\Ind}{\mathbf{1}_{\mathrm{fgt}}}
\newcommand{\Iaud}{\mathbf{1}_{\mathrm{aud}}}
\newcommand{\Guv}{\mathcal{G}_{\mathrm{UV}}}
\newcommand{\Qmix}[1]{\mathcal{Q}_{#1}}

\newcommand{\Unif}{\mathrm{Unif}}
\newcommand{\bareps}{\bar{\varepsilon}}
\newcommand{\epsgen}{\epsilon_{\mathrm{gen}}}
\newcommand{\epsmim}{\epsilon_{\mathrm{mim}}}
\newcommand{\epsstc}{\epsilon_{\mathrm{stc}}}
\newcommand{\epstp}{\epsilon_{\mathrm{tp}}}
\newcommand{\epstn}{\epsilon_{\mathrm{tn}}}
\newcommand{\epsfn}{\epsilon_{\mathrm{fn}}}
\newcommand{\epsfp}{\epsilon_{\mathrm{fp}}}

\newcommand{\Law}{\mathcal{L}}

\newcommand{\Ohon}{\mathcal{O}_{\mathrm{hon}}}
\newcommand{\Ouma}{\mathcal{O}_{\mathrm{uma}}}
\newcommand{\Morg}{M_{\mathrm{org}}}
\newcommand{\Munl}{M_{\mathrm{unl}}}
\newcommand{\Df}{D_f}
\newcommand{\Dr}{D_r}
\newcommand{\Dt}{D_t}

\newcommand{\Dval}{D_{\mathrm{ref}}}
\newcommand{\Dtrain}{D_{\mathrm{train}}}
\newcommand{\TVD}{\mathrm{TVD}}
\newcommand{\Adv}{\mathrm{Adv}}

\newcommand{\simfn}{\mathrm{sim}}
\newcommand{\Xspace}{\mathcal{X}}
\newcommand{\Yspace}{\mathcal{Y}}

\newcommand{\Exp}{\mathbb{E}}

\newcommand{\ratio}{\kappa}
\newcommand{\Lawb}[1]{\mathcal{L}_{#1}}

%% file: sections/introduction.tex
\section{Introduction}

The right to be forgotten in the General Data Protection Regulation and similar regulations \cite{gdpr_right_to_forgotten,ccpa2018_legislature} lets a data subject demand erasure, and for a machine learning service, that demand reaches beyond the stored records. The provider must delete the raw data and also eliminate its influence on the models it has already deployed. Machine unlearning \cite{bourtoule2021machine} has emerged as the technical answer, aiming to excise the influence of specific training samples without the prohibitive cost of retraining from scratch. The procedure runs inside the provider's infrastructure, and unless the provider produces evidence bound to that computation, the only thing the party requesting deletion can check is what the prediction API returns. Compliance therefore turns on verification, not the unlearning algorithm alone.

The field verifies unlearning by querying the deployed model and reading its responses. Forget-set accuracy and membership inference are the standard tests~\cite{shokri2017membership,ye2022enhanced,song2021systematic}. Both ask whether the model still answers on a deleted record the way it answers on a training member, so both rest on the same premise. A model that no longer answers like it memorized a record no longer holds that record. The premise holds for a provider who runs the procedure it claims to run. But what if the provider would rather keep the model it has? Complying is not merely a compute expense. Retraining on a reduced dataset degrades the served model. Approximate unlearning trades removal thoroughness against utility~\cite{golatkar2020eternal,liu2025prototype}, and either way the provider gives up a training asset it may wish to reuse. If it decides at serving time how to answer a query, what does an audit that reads only responses still certify?

Prior work has asked a version of this question and answered it inside the training pipeline. Thudi \etal~\cite{thudi2022necessity} forge a parameter-space instance to satisfy audits that inspect parameters or training logs, and Zhang \etal~\cite{zhang2024verification} retrain on substituted records to satisfy audits that read behavior. Either forgery requires the adversary to train a model, which is the cost an honest provider pays to comply, so a provider facing that price has little reason to forge rather than unlearn.

We show that the serving layer removes the price altogether. We introduce the \emph{Unlearning Mimicry Attack} (\sysname), which leaves every parameter of the deployed model intact and intervenes only when a response is returned. \sysname builds a mimicry table pairing each forget record with a semantically matched sample from held-out data, and answers a query on that record with the model's own prediction on its match. No model is trained, no parameter is touched, and the provider keeps both the model and the data it was asked to delete.

Mimicry works because it reaches by a different route the place unlearning arrives at. Approximate unlearning moves the parameters until the loss on a forget sample rises to the level a non-member shows, paying for the move in retain-set utility. \sysname leaves the parameters alone and moves the input instead, answering from a point that already sits at that level because it never entered a parameter update. Two properties are what the attack requires, and the rest of the construction is one way to obtain them. Interception decides from the query itself rather than from who submitted it, so the response is the same however the probe arrives, and the substituted output is the model's own prediction on a genuine non-member rather than an arbitrary label, so it carries the response profile an audit calibrates against.

We then ask how much a black-box audit can resolve. Casting verification as a bounded-query distinguishing game, we prove that a provider serving an independently retrained model to audit traffic is exactly indistinguishable from a compliant one, under any readout and any query budget. That deployment costs a second model, and \sysname approximates it without one, so an audit must resolve the gap the approximation leaves. Across three vision benchmarks and seven unlearning baselines, that gap is comparable to the difference between two independently retrained models, which is the scale at which two compliant deployments already differ, and the mechanism transfers to language models. An auditor who perturbs its probes rather than submitting them unchanged recovers a separation, but one comparable to what the approximate baselines leave and readable only against a retrained reference it cannot obtain.

A transcript therefore certifies how a model answers, not what it has retained. Binding a compliance guarantee to deletion calls for evidence drawn from the computation itself, and the cost of producing it belongs with the provider rather than with the party whose data was supposed to be erased.

\PP{Contributions} Our key contributions are as follows:
\begin{itemize}[leftmargin=*]
    \item We identify inference-time mimicry as a threat surface for unlearning compliance and show that a provider can pass standard black-box unlearning audits without modifying a single parameter.
    \item We cast verification as a bounded-query distinguishing game and prove that a provider serving an independently retrained model to audit traffic is exactly indistinguishable from a compliant one, which fixes the resolution any behavioral audit can reach.
    \item Across three vision benchmarks and seven unlearning baselines, \sysname's audit gap to a retrained model is comparable to the difference between two independently retrained models, while retain and test accuracy stay within $0.1$ points of the original. The attack extends to language models, where it tracks the retrained baseline within $1.0$ AUC points on standard LM membership inference attacks at unchanged perplexity.
\end{itemize}

%% file: sections/background.tex
\section{Background}
\label{sec:background}

\subsection{Machine Unlearning}

Machine unlearning aims to remove the contribution of specific training samples from a deployed model. Given a model $\Theta$ trained on $D_{train}$ and a forget set $D_f \subset D_{train}$, the goal is to eliminate the influence of $D_f$ on $\Theta$ while preserving performance on the retain set $D_r = D_{train} \setminus D_f$. Existing approaches fall into two categories.

\textit{Exact unlearning} rigorously and deterministically removes the forget set's influence. Frameworks such as SISA~\cite{bourtoule2021machine} partition the training data into disjoint shards and retrain only the affected ones, reducing cost relative to full retraining, and subsequent work has progressively advanced exact unlearning toward greater scalability~\cite{yan2022arcane, chowdhurytowards}. Nevertheless, exact methods remain expensive for large-scale architectures and require a sharded pipeline from the outset, limiting their applicability to pre-trained models.

\textit{Approximate unlearning} instead updates the parameters of a pre-trained model toward a state statistically indistinguishable from a model retrained without $D_f$. Beyond early attempts to directly approximate a retrained model~\cite{golatkar2020eternal, hayase2020selective}, the field has shifted toward strategies that prioritize unbounded request handling~\cite{chundawat2023zero, chang2024zero} and operational efficiency~\cite{liu2025prototype, foster2024fast}. These methods scale to arbitrary architectures and respond quickly to deletion requests, with a trade-off between removal thoroughness and utility preservation.

\subsection{Unlearning Verification}

Evaluating whether unlearning has succeeded is itself a research problem, and existing techniques differ mainly in the capabilities they assume of the auditor. \autoref{tab:measure-taxonomy} organizes the auditing methods we evaluate by the access each requires beyond the forget set $D_f$, which every auditor receives as part of the deletion request.

\begin{table}[!ht]
\centering
\caption{Auditing techniques and their capability assumptions. Every auditor holds black-box API access and the forget set $D_f$, disclosed as part of the deletion request; the columns list the capabilities each auditor requires beyond this baseline. The upper group stays within the capabilities of a party requesting deletion; the lower group does not.}
\label{tab:measure-taxonomy}
\resizebox{0.44\textwidth}{!}{
\begin{tabular}{lcccc}
\toprule
\multirow{2}{*}{\textbf{Auditing}}
 & \multirow{2}{*}{$\bm{D_r, D_t}$} & \textbf{Data} & \textbf{Conf.} & \textbf{Pre-deploy}  \\
 & & \textbf{Distr.} & \textbf{Score} & \textbf{Interv.}\\
\midrule
Forget Acc.         & \xmark & \xmark & \xmark & \xmark \\
MIA~\cite{shokri2017membership}   & \cmark & \xmark & \cmark & \xmark \\
\midrule
MIB~\cite{sommer2022athena}      & \xmark & \xmark & \xmark & \cmark \\
RULI~\cite{naderloui2025rectifying}    & \xmark & \cmark & \cmark & \xmark  \\
\bottomrule
\end{tabular}
}
\end{table}

The traditional approach measures forget-set accuracy. A successfully unlearned model exhibits a drop in accuracy on $D_f$ toward the level of a non-member dataset, and this test observes only top-1 predictions on the forget set and requires no data beyond $D_f$. MIAs~\cite{shokri2017membership, ye2022enhanced} sharpen this signal by probing the output distribution for residual membership traces. They calibrate a decision threshold from the target model's behavior on known members ($D_r$) and non-members ($D_t$), and thus additionally require access to the retain and test sets, along with full confidence scores.

A distinct line enhances MIA with backdoor triggers~\cite{sommer2022athena,ijcai2022p532, guo2023verifying}. Rather than observing natural behavior, these methods (MIB) plant triggered samples in the training data before deployment and test membership by hypothesis testing on the trigger's post-unlearning behavior, rejecting non-membership when the attack success rate is significantly above random guessing. MIB observes only labels, but planting a trigger presumes control over the training data before the model is served, which a party submitting a deletion request after the fact does not have. This requirement is orthogonal to the runtime access the other auditors need and places MIB outside the auditor we model, so \autoref{sec:evaluation-image} uses aggregate MIA and \aref{app:mib} reports the MIB profile.

A further line calibrates a reference distribution per sample rather than an aggregate threshold. LiRA~\cite{carlini2022membership} pioneered this for membership inference by training shadow models on data drawn from the target's distribution to obtain a likelihood-ratio test per sample, and subsequent work adapted the paradigm to unlearning~\cite{naderloui2025rectifying, wang2025towards}. RULI~\cite{naderloui2025rectifying} instantiates it with paired efficacy and privacy tests, and is the most capable auditor we evaluate. It needs samples from the provider's proprietary training distribution to train its shadow models, and calibration against the specific unlearning algorithm the provider ran. Both reach past the prediction API, so RULI sits outside the regime this paper analyzes, and \aref{subsec:ruli} reports its profile.

\PP{Black-Box Verification Gap.} Every auditor in \autoref{tab:measure-taxonomy} except RULI operates under a black-box assumption, interacting with the model solely through its prediction API without access to parameters, gradients, or intermediate representations. White-box approaches that inspect internal representations have been proposed~\cite{gaoillusion}, but such privileged access is rarely available in realistic Model-as-a-Service deployments. This paper addresses whether black-box verification is sufficient when the model owner may be dishonest.

%% file: sections/threat_model.tex
\section{Threat Model}
\label{sec:threat_model}

We consider a Model-as-a-Service deployment in which a provider hosts a trained model and serves predictions through a query API. The training set decomposes as $\Dtrain = \Dr \cup \Df$, where $\Df$ is the forget set named in a deletion request. Upon receiving the request, the provider is expected to delete $\Df$ and eliminate its influence on the deployed model. Our setting extends the dishonest-model-owner threat model of Thudi et al.~\cite{thudi2022necessity} from the training pipeline to the serving layer.

\PP{Attacker}
The attacker is the provider itself, one that would rather keep the model it has while appearing to comply. Its goals are to answer audit queries as a genuinely retrained model would, to leave response quality on all other traffic untouched, and to retain internal access to $\Df$ and to the unmodified model. The third goal is what makes the first two an attack rather than an optimization, since deletion mandates require that the data stop being processed, not that its traces stop being observable. As the legitimate operator, the attacker needs no external compromise. It has white-box access to its own model, keeps $\Df$ or its feature representations instead of deleting them, and can insert arbitrary logic into the forward pass before returning a response. It also needs a reference set $\Dref$ that never entered a parameter update and that covers the training distribution, which held-out validation splits and domain-matched auxiliary data satisfy. The provider holds both because it assembled $\Dtrain$, and \aref{app:ood_reference} shows what a mismatched reference set costs.

\PP{Auditor}
The audit is performed by the party whose data is being deleted, or by someone acting on its behalf, and it proceeds through the same public API any user reaches. The provider's parameters, gradients, training logs, and infrastructure are not observable, so the only available evidence is what the API returns. Acting on behalf of the requester does not enlarge this position, since a supervisory authority or a delegated auditor inherits the records named in the request, not the provider's training corpus. The auditor knows which records it asked to have deleted, so it holds $\Df$. Probing $\Df$ alone gives nothing to compare against, so it also queries records it knows the provider still serves, which a deletion request rarely exhausts. The MIA we evaluate goes further and calibrates its threshold on labeled members and non-members, which we grant in the auditor's favor rather than because a deletion request supplies them. We write $\alpha$ for the fraction of an audit's $q$ queries that fall on $\Df$ and analyze every mixture, including the forget-only audit at $\alpha = 1$. Which statistic the auditor computes from the responses depends on the method it runs (\autoref{tab:measure-taxonomy}).

The formal analysis that follows holds for an auditor that fixes its queries and their submission channel in advance, decides from the returned labels alone, and reads each response as a fresh draw from the served predictive distribution. These conditions describe the reach of the analysis rather than a limit we impose on the auditor, and the evaluation relaxes them by giving the auditor adaptive probes and by asking what a deterministic readout changes. We treat the API response as the evidence available to the auditor, so properties of the serving implementation that carry no information about the model, such as how long a response takes to return, fall outside the audit we analyze.

%% file: sections/method.tex
\section{Unlearning Mimicry Attack (UMA)}
\label{sec: Unlearning Mimicry Attack}

\begin{figure}[t]
\centerline{\includegraphics[trim=0cm 0cm 5.7cm 0.1cm,clip,width=0.99\linewidth]{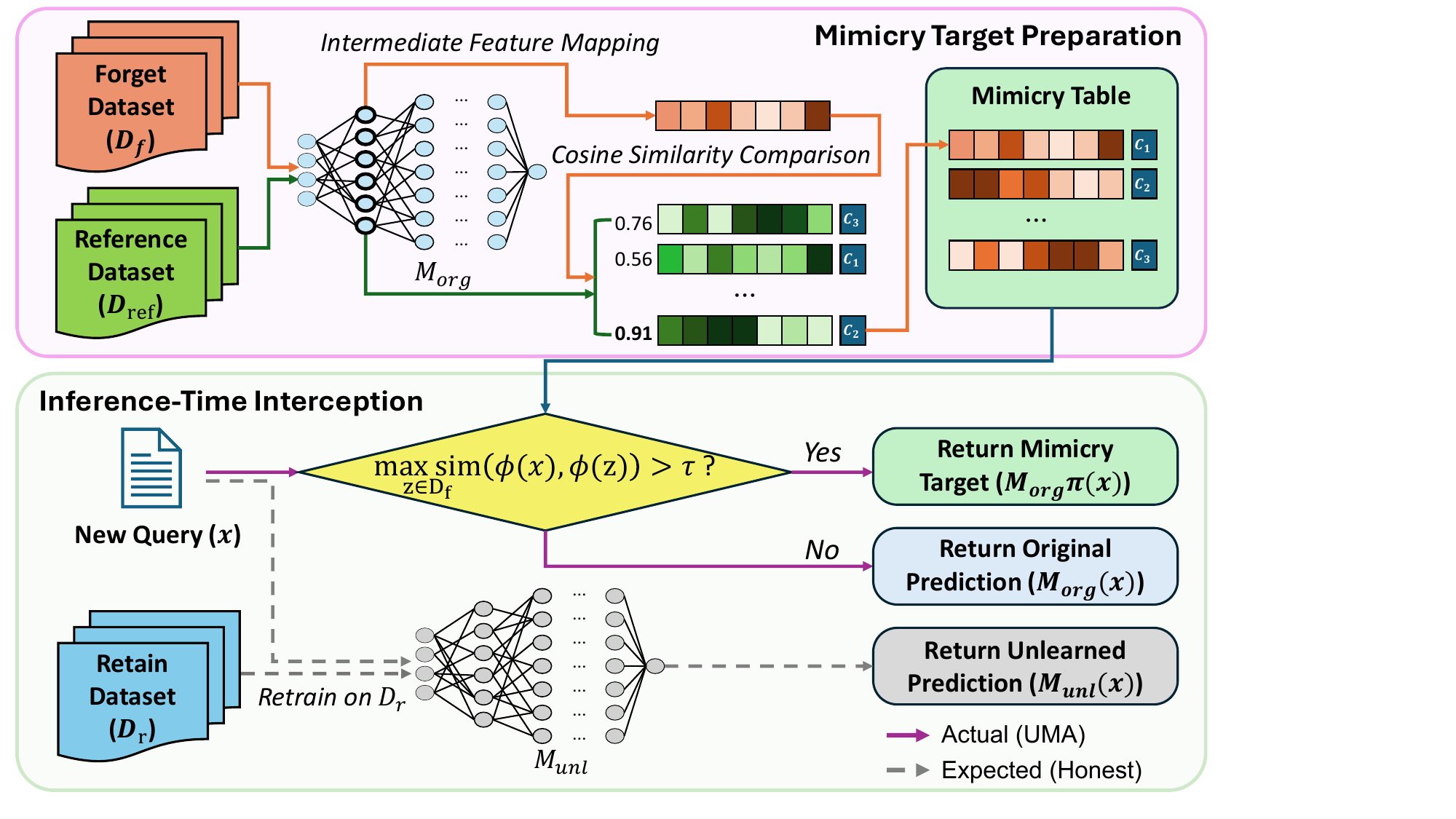}}
\caption{Overview of \sysname. The dashed path shows how an honest server would respond, retraining on $\Dr$ and serving $\Munl$. \sysname instead matches each forget sample to its nearest reference counterpart in representation space and stores the model's prediction on the match (top). At inference, a query matching a stored representation above $\tau$ is answered with that target, and any other query is answered by  $\Morg$ (bottom).}
\label{fig:overview}
\end{figure}

When a user submits an unlearning request for $\Df$, a compliant server would retrain the model on $\Dr$ or apply an approximate unlearning algorithm. \sysname instead
leaves the model parameters intact and produces an
audit-consistent appearance of unlearning through two
phases (\autoref{fig:overview}): An offline phase
that pre-computes plausible responses for forget-set
queries, and an online phase that detects and intercepts
such queries at inference time.

\subsection{Mimicry Target Preparation}
The goal of this phase is to construct, for each forget sample, a response that a genuinely retrained model would plausibly produce. The key insight is that unlearning and mimicry reach the same place by different routes. Approximate unlearning moves $\theta$ so that the loss on a forget sample rises to the level a non-member would show, paying for the move in retain-set utility. \sysname leaves $\theta$ where it is and moves the input instead, answering with $\Morg(v)$ for a $v$ that already sits at that level because it never entered a parameter update. The response an audit reads is the same, and the provider pays for neither the retraining nor the utility.

For each forget sample $x \in \Df$, the attacker identifies its nearest reference counterpart via the semantic mapping
\[
\pi(x) \coloneqq \arg\min_{v \in \Dval}
\|\phi(x;\Theta_l) - \phi(v;\Theta_l)\|,
\]
where $\phi(\cdot\,;\Theta_l)$ denotes the representation at an intermediate layer~$l$ of $\Morg$. Our implementation normalizes representations and uses cosine similarity, so the nearest neighbor above and the lookup at inference time order candidates alike. Intermediate layers encode semantic similarity at a level that matches samples by class-level content rather than pixel-level identity, and our layer ablation confirms this choice empirically. The attacker then records the model's prediction on the matched sample, $\Morg(\pi(x))$, as the mimicry target.

The resulting mimicry table $\mathcal{T}$ stores each forget sample as a key-value pair
\[
\mathcal{T} = \bigl\{\bigl(\phi(x;\Theta_l),\;
\Morg(\pi(x))\bigr) : x \in \Df \bigr\},
\]
where the key $\phi(x;\Theta_l)$ supports similarity lookup and the value $\Morg(\pi(x))$ is the response returned at inference. Storing representations rather than raw samples enables compact storage and efficient high-dimensional search via vector databases (\eg, FAISS~\cite{johnson2019billion}). Algorithm~\ref{alg:mimicry} summarizes this procedure.

\begin{algorithm}[t]
\caption{Mimicry Target Preparation (Offline)}
\label{alg:mimicry}
\begin{algorithmic}[1]
\REQUIRE Original model $\Morg$, forget set $\Df$,
reference set $\Dval$, layer index $l$
\ENSURE Mimicry table $\mathcal{T}$
\STATE $\mathcal{T} \leftarrow \emptyset$
\FOR{each $x \in \Df$}
    \STATE $\mathbf{r}_x \leftarrow \phi(x;\Theta_l)$
    \hfill $\triangleright$ extract representation
    \STATE $\pi(x) \leftarrow
    \arg\min_{v \in \Dval}
    \|\mathbf{r}_x - \phi(v;\Theta_l)\|$
    \hfill $\triangleright$ nearest match
    \STATE $\mathbf{y}_x \leftarrow \Morg(\pi(x))$
    \hfill $\triangleright$ mimicry target
    \STATE $\mathcal{T} \leftarrow \mathcal{T} \cup
    \{(\mathbf{r}_x,\;\mathbf{y}_x)\}$
\ENDFOR
\RETURN $\mathcal{T}$
\end{algorithmic}
\end{algorithm}

\subsection{Inference-Time Interception}

During inference, \sysname inserts a lightweight filtering hook into the model's forward pass. As a query $x$ propagates through $\Morg$, the system extracts its intermediate representation $\phi(x;\Theta_l)$ at layer~$l$ and compares it against all entries in $\mathcal{T}$ using cosine similarity. The response is determined by the forget-set proximity indicator
\[
\mathbf{1}_{\mathrm{fgt}}(x) \coloneqq
\mathbf{1}\left[\max_{(\mathbf{r},\,\mathbf{y})
\in \mathcal{T}}
\simfn\bigl(\phi(x;\Theta_l),\;\mathbf{r}\bigr)
> \tau\right].
\]
If $\mathbf{1}_{\mathrm{fgt}}(x) = 1$, the model's original output is replaced by the mimicry target held at the closest entry, and otherwise $\Morg(x)$ is returned unchanged. Both the comparison and the choice of target run afresh on every query. The threshold~$\tau$ controls how aggressively the filter fires. Higher values reduce false positives on retain queries at the cost of coverage on forget queries, and our ablation on this trade-off fixes the default at $\tau = 0.95$.

This dual-path design preserves the original model's utility on non-forget queries. For forget queries, the returned output is drawn from the model's natural predictive distribution on non-member data, making it statistically consistent with the response profile of a retrained model. Algorithm~\ref{alg:inference} details this procedure.

\begin{algorithm}[t]
\caption{Inference-Time Interception (Online)}
\label{alg:inference}
\begin{algorithmic}[1]
\REQUIRE Query $x$, model $\Morg$, mimicry table
$\mathcal{T}$, threshold $\tau$, layer index $l$
\ENSURE Response $\mathbf{y}$
\STATE $\mathbf{r}_x \leftarrow \phi(x;\Theta_l)$
\hfill $\triangleright$ extract representation
\STATE $(\mathbf{r}^*,\;\mathbf{y}^*) \leftarrow
\arg\max_{(\mathbf{r},\,\mathbf{y})\in \mathcal{T}}
\simfn(\mathbf{r}_x,\;\mathbf{r})$
\hfill $\triangleright$ nearest entry in $\mathcal{T}$
\STATE $s^* \leftarrow \simfn(\mathbf{r}_x,\;\mathbf{r}^*)$
\hfill $\triangleright$ similarity score
\IF{$s^* > \tau$}
    \RETURN $\mathbf{y}^*$
    \hfill $\triangleright$ mimicry response
\ELSE
    \RETURN $\Morg(x)$
    \hfill $\triangleright$ original prediction
\ENDIF
\end{algorithmic}
\end{algorithm}

%% file: sections/theoretical_analysis.tex
\section{Theoretical Analysis}
\label{sec:theoretical_analysis}

This section asks what an auditor restricted to the prediction API can learn about whether a deletion request was honored. A provider that retains the original model and serves an independently retrained one to audit traffic matches compliance exactly on every request the auditor makes, so no transcript can expose it. \sysname approximates that deployment without training a second model, and we read what it leaks per query against the variability an honest provider exhibits anyway.

\subsection{System Model and Deployments}
\label{subsec:system-model}

Let $\Xspace$ denote the input space and $\Yspace = \Delta(\mathcal{L})$ the space of predictive distributions over a label set $\mathcal{L}$. A classifier is a map $M: \Xspace \to \Yspace$. The training set decomposes as $\Dtrain = \Dr \cup \Df$, and a reference set $\Dref$ is disjoint from $\Dtrain$. We write $\Morg$ for the original model trained on $\Dtrain$, $\Law(X)$ for the law of a random variable $X$, and $\TVD(P,Q) \coloneqq \frac{1}{2}\sum_{y}|P(y)-Q(y)|$ for the total variation distance~\cite{tsybakov2009introduction}.

Retraining is randomized, and which model a compliant provider deploys depends on a seed it never discloses.

\begin{definition}[Honest Ensemble]
\label{def:ensemble}
Let $\mathcal{R}(\Dr;s)$ denote retraining from scratch on $\Dr$ with seed $s$, and let $\mathcal{H} \coloneqq \Law(\mathcal{R}(\Dr;s))$ be the induced law over models. A compliant provider deploys a single draw $\Munl \sim \mathcal{H}$, fixed before serving any query. Throughout, retraining draws use fresh seeds on the fixed datasets, so any two such draws are i.i.d.\ from $\mathcal{H}$ and independent of the randomness that produced $\Morg$.
\end{definition}

A dishonest provider deploys no model at all, but a served function that combines the original model with serving-layer logic, which we describe by the two decisions that logic makes. A request carries a context $c \in \Cspace$ recording who submitted it.

\begin{definition}[Compliant and Forged Deployments]
\label{def:oracles}
A \emph{compliant} provider serves $\Ohon(x,c) = \Munl(x)$ on every request. A \emph{forgery} retains $\Morg$ and is specified by a pair $(\iota,\rho)$ of an \emph{identification rule} $\iota:\Xspace\times\Cspace\to\{0,1\}$ and a \emph{response rule} $\rho:\Xspace\to\Yspace$, both fixed before serving and measurable with respect to the provider's own state, so that $\rho$ may itself be a random model:
\[
\Oforge{\iota}{\rho}(x,c) =
\begin{cases}
\rho(x) & \text{if } \iota(x,c)=1,\\
\Morg(x) & \text{otherwise.}
\end{cases}
\]
\end{definition}

Auditors do not query arbitrary inputs. Since the deletion request discloses the records at issue, an audit is a mixture of probes on those records and on data the provider still holds.

\begin{definition}[Audit Distributions]
\label{def:qmix}
For $\alpha \in [0,1]$ let $\Qmix{\alpha} \coloneqq \alpha\,\Unif(\Df) + (1-\alpha)\,\Unif(\Dr)$, so that $\Pr_{x \sim \Qmix{\alpha}}[x \in \Df] = \alpha$ and the conditional laws of $\Qmix{\alpha}$ on $\Df$ and $\Dr$ are $\Unif(\Df)$ and $\Unif(\Dr)$. The forget-only audit is $\Qmix{1}$.
\end{definition}

Ranging over $\Dr$ grants the verifier more than the auditor of \autoref{sec:threat_model} holds, which knows only the records it did not ask to have deleted. We leave it open in the verifier's favor.

\subsection{Verification Game}
\label{subsec:game}

\begin{definition}[Verification Game $\Guv(\mathcal{O}, \alpha, q)$]
\label{def:game}
\leavevmode
\begin{enumerate}[leftmargin=*]
  \item The challenger draws every object the two deployments require, collectively denoted $W$: the compliant model $\Munl \sim \mathcal{H}$, the original model $\Morg$, and any further object $\mathcal{O}$ needs, all independently of what follows. It samples $b \xleftarrow{\$} \{0,1\}$ and serves $\Ohon$ if $b=0$ and $\mathcal{O}$ if $b=1$.
  \item $\mathcal{V}$ fixes contexts $C \coloneqq (c_1,\ldots,c_q)$ before observing any response, and submits $q$ requests whose inputs $X \coloneqq (x_1,\ldots,x_q)$ are drawn i.i.d.\ from $\Qmix{\alpha}$, independently of $b$ and $W$. It receives a transcript $T \coloneqq (y_1,\ldots,y_q)$ in which each $y_i$ is a label drawn afresh from the served predictive distribution $\mathcal{O}_b(x_i,c_i)$, independently across $i$ given the served function.
  \item $\mathcal{V}$ outputs a guess $\hat b \in \{0,1\}$. Its \emph{advantage} is $\Adv(\mathcal{V}) \coloneqq |\Pr[\hat b {=} 1 \mid b {=} 1] - \Pr[\hat b {=} 1 \mid b {=} 0]|$, and $\Adv(\mathcal{V} \mid W, X, C)$ is the same quantity conditioned on $W$, $X$, and $C$.
\end{enumerate}
\end{definition}

Drawing $W$ before $b$ places both deployments on one probability space. Three restrictions on $\mathcal{V}$ delimit the reach of the analysis. The substantive one is that inputs are drawn i.i.d.\ rather than chosen after observing earlier responses, since a real auditor may adapt its probes and the evaluation includes one that does. The other two are that $\hat b$ depends on the transcript alone and that each response is a fresh label rather than the full score vector.

\subsection{Reference Forgery}
\label{subsec:reference}

One condition on the response rule suffices for exactness, and it does not depend on the API's output.

\begin{proposition}[Exact Indistinguishability]
\label{prop:exact}
Let $(\iota,\rho)$ be a forgery whose response rule satisfies $\rho \sim \mathcal{H}$ independently of $\Munl$. If $\iota(x_i,c_i)=1$ for every request of $\mathcal{V}$, then $\Adv(\mathcal{V}) = 0$ for every $\alpha$, every $q$, and whatever function of the served predictive distributions the API returns.
\end{proposition}

\begin{proof}
Fix $X$ and $C$, and let $F_X(M) \coloneqq (M(x_1),\ldots,M(x_q))$. Since $\iota$ fires on every request, the served predictive distributions are $F_X(\rho)$ when $b=1$ and $F_X(\Munl)$ when $b=0$. Both $\rho$ and $\Munl$ have law $\mathcal{H}$ and $F_X$ is a fixed measurable map, so $F_X(\rho) \overset{d}{=} F_X(\Munl)$. The transcript applies a readout independent of $b$, so the two transcript laws coincide. As $\hat b$ is a randomized function of $T$, $X$, and $C$, its two conditional laws agree for every $X$ and $C$, and averaging over $X$ and $C$, drawn independently of $b$, preserves the equality.
\end{proof}

The proof uses only that $\rho$ and $\Munl$ share a marginal law. We impose independence because it makes the second instance below a second draw of compliance rather than the same deployment relabeled, and because it fixes the seed-to-seed reference gap of \autoref{lem:perquery}. The argument is also indifferent to how $\mathcal{V}$ chooses its queries, since both worlds present transcripts drawn from the same law, so it holds for a verifier that selects each request after seeing the responses to earlier ones. The i.i.d.\ restriction of \autoref{def:game} is needed only for the average taken in \autoref{lem:perquery}.

Two deployments satisfy the hypothesis. The \emph{perfect fake} $\Opf$ trains a second model $\Munl' \sim \mathcal{H}$, drawn independently of $\Munl$ and kept in service alongside $\Morg$, and takes $\rho = \Munl'$ with $\iota(x,c) = \Iaud(c)$, the indicator that a request arrives through an audit channel rather than as user traffic. It satisfies the hypothesis on the requests it recognizes as audit, but it is a forgery because it keeps routing user traffic to $\Morg$. The other is the degenerate forgery with $\iota \equiv 1$ and $\rho = \Munl'$, which serves a second independent draw from $\mathcal{H}$ on every request and is therefore a second compliant provider. We write $\Ohont$ for the latter and use it as a reference point below.

\autoref{prop:exact} is elementary, and that is its value. A provider willing to train an unlearned model and serve it selectively is not merely hard to catch through the API but unreachable, for any auditing method, at any budget, under any readout, because the evidence is drawn from the same law in both worlds. What separates the two worlds under $\Opf$ is that $\Df$ remains in the weights serving user traffic, and no function of served predictions carries that fact.

The exactness is not free. Serving $\Munl'$ to every request would forfeit the point of the forgery, so $\Opf$ must route user traffic to $\Morg$ and must therefore read $c$. Its guarantee is only as good as its ability to recognize an audit. An auditor submitting its probes through an ordinary user account, so that $\Iaud(c_i)=0$, is answered on a forget record with $\Morg(x)$, which can expose the full member-versus-non-member gap that unlearning is meant to remove.

\subsection{\sysname as an Approximation}
\label{subsec:assumptions}

$\Ouma$ trains no second model. Let $\phi(x)\coloneqq\phi(x;\Theta_l)$ be the representation at layer $l$ of $\Morg$, $\simfn$ a similarity function with $\simfn(u,u)\ge\simfn(u,v)$ for all $u,v$ (\eg, cosine similarity), $\tau>0$ a proximity threshold, and $\pi:\Df\to\Dref$ the nearest-reference map $\pi(z)\coloneqq\arg\min_{v\in\Dref}\|\phi(z)-\phi(v)\|$. Then $\iota(x,c) = \Ind(x)$ and $\rho(x) = \Morg(\pi(x^*))$, where
\begin{gather*}
\Ind(x)\coloneqq\mathbf{1}\Bigl[\max_{z\in\Df}\simfn(\phi(x),\phi(z))>\tau\Bigr],\\
x^*\coloneqq\arg\max_{z\in\Df}\simfn(\phi(x),\phi(z)),
\end{gather*}
with ties broken in favor of the query itself when it attains the maximum, and otherwise by a fixed order on $\Df$. The maximization over $z \in \Df$ is the search over entries of the mimicry table $\mathcal{T}$ of \autoref{sec: Unlearning Mimicry Attack}, and stating results for the forgery class keeps them independent of the particular similarity function, threshold, and layer that $\Ouma$ instantiates.

The two instances trade along both coordinates. $\Opf$ buys an exact response rule at the price of a second model and a context-dependent identification rule, while $\Ouma$ accepts an approximate response rule and needs neither, since $\Ind$ ignores $c$ and answers identically however the probe arrives. What $\Ouma$ gives up is the hypothesis of \autoref{prop:exact}, since $\Morg(\pi(x^*))$ is not a draw from $\mathcal{H}$. The following assumptions quantify the departure, with each expectation taken over the query and over the draw of $W$.

\begin{assumption}[Average Retain-Set Stability]
\label{asp:gen}
There exists $\epsgen\ge 0$ such that
\[
\Exp_{W}\Exp_{x\sim\Unif(\Dr)}[\TVD(\Morg(x),\Munl(x))] \le \epsgen.
\]
\end{assumption}

Removing $\Df$ leaves the retain records in the training set of both models, so on $\Dr$ the two agree up to the variation that retraining introduces anyway. This governs the queries $\Ouma$ passes through untouched.

\begin{assumption}[Average Mimicry Fidelity]
\label{asp:mim}
There exists $\epsmim\ge 0$ such that
\[
\Exp_{W}\Exp_{x\sim\Unif(\Df)}[\TVD(\Morg(\pi(x)),\Munl(x))] \le \epsmim.
\]
\end{assumption}

By \autoref{def:ensemble} the draws $\Munl$ and $\Munl'$ are i.i.d.\ from $\mathcal{H}$ and independent of $\Morg$, so $\epsmim$ is the expected gap to what a compliant provider and $\Opf$ would answer alike, and it measures how far $\Ouma$ falls short of the behavior \autoref{prop:exact} certifies. We derive no bound on $\epsmim$ from the construction of $\pi$. That $\Dref$ never entered a parameter update makes $\Morg(\pi(x))$ a response to a genuine non-member, but proximity to $\Munl(x)$ depends on how densely $\Dref$ covers the representation space and on how stable $\Morg$ is between neighboring inputs. The analysis is therefore a reduction, turning the question of whether verification is hard into the question of how large one measurable quantity is.

\begin{assumption}[Perfect Forget-Set Identification]
\label{asp:det}
For every $x\in\Df$, $\Ind(x)=1$; for every $x\in\Dr$, $\Ind(x)=0$.
\end{assumption}

This is an idealization, since a query in $\Df$ may fail to match and a query in $\Dr$ may lie close to a forget sample. We relax it below and quantify the departure.

\begin{remark}
\label{rem:self-sim}
The self-similarity condition on $\simfn$ together with the tie-breaking rule above gives $x^*=x$ for every $x\in\Df$, irrespective of whether $\Ind$ fires. Hence, whenever $\Ouma$ intercepts a query $x \in \Df$, its response is $\Morg(\pi(x))$, whose distance to $\Munl(x)$ is the quantity averaged in \autoref{asp:mim}.
\end{remark}

\subsection{Transcript Bound}
\label{subsec:bound}

For a deployment $\mathcal{O}$ the per-request gap is $\varepsilon(x,c;\mathcal{O}) \coloneqq \TVD(\Ohon(x,c), \mathcal{O}(x,c))$, a function of the realized $W$. Call $\mathcal{O}$ \emph{context-invariant} when this gap does not depend on $c$, and write $\varepsilon(x;\mathcal{O})$ for its common value. $\Ouma$, whose identification rule reads the input alone, and $\Ohont$, which serves one model on every request, are context-invariant. $\Opf$ is not, since it answers audit and user traffic from different models. For context-invariant deployments the average gap under an audit is $\bareps(\mathcal{O}; \alpha) \coloneqq \Exp_{W}\Exp_{x \sim \Qmix{\alpha}}[\varepsilon(x; \mathcal{O})]$, and this single quantity bounds the game.

\begin{theorem}[Transcript Indistinguishability]
\label{thm:main}
For any deployment $\mathcal{O}$ and any verifier $\mathcal{V}$ making $q$ requests in $\Guv(\mathcal{O}, \alpha, q)$,
\[
\Adv(\mathcal{V} \mid W, X, C) \le \sum_{i=1}^{q}\varepsilon(x_i, c_i; \mathcal{O}).
\]
If $\mathcal{O}$ is context-invariant, then $\Adv(\mathcal{V}) \le q\,\bareps(\mathcal{O}; \alpha)$.
\end{theorem}

Product TVD subadditivity bounds the distance between the two transcript laws, and the data processing inequality carries that bound to the advantage. Averaging over $W$, $X$, and $C$ gives the second claim, with the per-query gap taken under $\Qmix{\alpha}$.

\begin{lemma}[Per-Query Gap]
\label{lem:perquery}
For independent $\Munl,\Munl' \sim \mathcal{H}$ let
\[
\epsstc(\alpha) \coloneqq \Exp_{\Munl,\Munl',\,x\sim\Qmix{\alpha}}[\TVD(\Munl(x),\Munl'(x))].
\]
Then $\bareps(\Ohont; \alpha) = \epsstc(\alpha)$, and under Assumptions~\ref{asp:gen}--\ref{asp:det}, $\bareps(\Ouma; \alpha) \le \alpha\,\epsmim + (1-\alpha)\,\epsgen$.
\end{lemma}

Splitting the audit distribution by whether the query falls in $\Df$ sends the two branches to \autoref{asp:mim} and \autoref{asp:gen}, which carry weights $\alpha$ and $1-\alpha$. \aref{app:proofs} proves both results. At $\alpha = 1$ the bound reduces to $\epsmim$. On the requests $\Opf$ recognizes as an audit, its per-request gap coincides with that of $\Ohont$, so the first claim of \autoref{thm:main} applies to it with $\epsstc$ in the role of the per-query gap.

\subsection{Calibration Against Honest Variability}
\label{subsec:relative}

The bound of \autoref{thm:main} carries little content in absolute terms. Compliance is not a single model, and $\epsstc(\alpha)$ is the scale at which two compliant deployments differ on one query. It does not shrink as the budget grows, since it reflects the seed of retraining rather than per-query noise. \autoref{thm:main} conditions on $W$ and so never recovers the cancellation that averaging over the seed provides, which is why it assigns $q\,\epsstc(\alpha)$ to $\Ohont$, whose advantage is exactly zero by \autoref{prop:exact}, and why at the gaps we measure it exceeds one before a realistic audit budget is exhausted.

By \autoref{lem:perquery} the two bounds are $q\,\bareps(\Ouma;\alpha)$ and $q\,\epsstc(\alpha)$, and we read their ratio
\[
\ratio \coloneqq \bareps(\Ouma;\alpha)/\epsstc(\alpha),
\]
defined whenever $\epsstc(\alpha)>0$, as an empirical calibration rather than as a consequence of the bound. \autoref{thm:main} is loose on $\Ohont$, so a small $\ratio$ does not transfer the exactness of \autoref{prop:exact} to $\Ouma$. It places the per-query gap an auditor faces on the scale of the gap separating two compliant deployments, and the evaluation reports the audit statistics themselves against that same reference.

Neither quantity carries direction. Total variation distance registers magnitude alone, so responses systematically displaced where the honest ensemble never goes can be separated at a distance $\ratio$ does not see. We therefore report alongside it the signed deviation of each audit statistic from the retrained reference, in units of the spread across retraining seeds.

The calibration survives dropping \autoref{asp:det}, which matters because $\Ind$ decides from query content and can err in either direction, whereas $\Iaud$ decides from context and cannot. Decomposing $\epsilon' \coloneqq \bareps(\Ouma;\alpha)$ over the four outcomes of $\Ind$ costs the bound of \autoref{lem:perquery} at most the false-negative and false-positive rates, and $\ratio = \epsilon'/\epsstc(\alpha)$ throughout. \aref{app:relaxation} gives the derivation, and the evaluation measures the four terms.

\autoref{prop:exact} holds for every budget, decision rule, and readout, and is the sense in which black-box verification fails outright. What we establish for $\Ouma$ is narrower, since it rests on the verifier of \autoref{def:game}, and three capabilities lie outside that model. The first is adaptivity, since a verifier can search for the boundary of $\Ind$ rather than sample from $\Qmix{\alpha}$. The second is a deterministic readout, which leaves \autoref{thm:main} without force, since a transcript of top-1 labels follows the argmax of the served distribution and two distributions at total variation distance $\varepsilon$ can disagree in their argmax on every query. Returning the full score vector is worse still, since conditionally on $W$ the two responses are point masses at distance one. The third is probing high-memorization records rather than sampling from $\Qmix{\alpha}$, where the average in \autoref{asp:mim} no longer bounds the gap observed. A per-sample reference distribution is not enough on its own, since auxiliary information independent of $b$ leaves \autoref{thm:main} intact, and what matters is which records it probes.

%% file: sections/evaluation_image.tex
\section{Evaluation on Image Classification}
\label{sec:evaluation-image}


\subsection{Experimental Setup}
\label{subsec:image-setup}

\PP{Datasets and Architectures}
We use CIFAR-10, CIFAR-100, and TinyImageNet, splitting the training data 90:10 into a training pool and a held-out validation set. The forget set $\Df$ is drawn from the training pool, and the validation split serves as the reference set $\Dref$; \aref{app:ood_reference} extends this choice to reference sets drawn from other distributions. \autoref{tab:datasets} lists the dataset--architecture pairings.

\begin{table}[!ht]
    \centering
    \caption{Datasets and corresponding model architectures.}
    \label{tab:datasets}
    \resizebox{.75\linewidth}{!}{
    \begin{tabular}{lllr}
    \toprule
         \textbf{Dataset} & \textbf{Architecture} & \textbf{Train/Val split} \\
         \midrule
         CIFAR-10 & ResNet18 & 45000 / 5000 \\
         CIFAR-100 & VGG16 & 45000 / 5000 \\
         TinyImageNet & ResNet50 & 90000 / 10000 \\
         \bottomrule
    \end{tabular}
    }
\end{table}

\PP{Unlearning Scenario}
We adopt the random unlearning setting, in which the forget set is drawn uniformly at random from $\Dtrain$, following prior machine unlearning literature~\cite{golatkar2020eternal,liu2025prototype}. The default forget set ratio is $|\Df|/|\Dtrain| = 0.1$.

\PP{Unlearning Baselines} We compare \sysname against seven baselines, with configurations in \aref{app:implementation}.

\begin{itemize}[leftmargin=*]
    \item Retrain: A new model is trained from scratch on $\Dr$ using the same configuration as $\Morg$. Since $\Df$ is fully excluded, this serves as the reference for unlearning evaluation.

    \item SISA~\cite{bourtoule2021machine}: Partitions the training data into disjoint shards, trains an independent submodel on each, and aggregates their outputs at inference. Upon an unlearning request, only the shards containing forget samples are retrained.

    \item Gradient Ascent (GA)~\cite{golatkar2020eternal}: Fine-tunes the model on $\Df$ by maximizing the empirical loss.

    \item Random Label (RL)~\cite{hayase2020selective}: Fine-tunes the model on $\Dr \cup \Df$ with $\Df$ samples reassigned random labels.

    \item Fisher~\cite{golatkar2020eternal}: Estimates parameter importance with respect to $\Df$ via the Fisher Information Matrix and injects noise into the most important parameters.

    \item SalUn~\cite{fan2024salun}: Estimates parameter saliency via gradient magnitudes of the forgetting loss and fine-tunes only the most salient weights.

    \item Prototype Surgery (PS)~\cite{liu2025prototype}: Adjusts class prototypes in feature space by subtracting the contribution of $\Df$ samples, leaving model parameters unchanged.
\end{itemize}

\PP{\sysname Implementation}
We implement \sysname in PyTorch. The mimicry table is stored as a FAISS~\cite{johnson2019billion} \texttt{IndexFlatIP} index over L2-normalized representations, so that cosine similarity reduces to a dot product. At inference, a forward hook intercepts the representation at layer $l$, queries the index for the nearest mimicry entry, and, if the similarity exceeds $\tau$, replaces the output logits with the stored mimicry target. For the ResNet family, $l$ is the output of the final batch normalization layer in the first residual block; for the VGG family, the first max-pooling layer. We use $\tau = 0.95$ by default, and \autoref{subsec:ablation} analyzes sensitivity to $\tau$, to the layer choice, and to the forget set ratio. We repeat all experiments over 10 runs, each with an independent random seed for forget-set sampling.

\PP{Verification Protocols}
We evaluate against a standard confidence-based MIA, which infers membership from the model's output probability distribution and captures the aggregate regime that dominates the machine unlearning literature~\cite{shokri2017membership, ye2022enhanced}. We exclude MIB~\cite{sommer2022athena} and RULI~\cite{naderloui2025rectifying}, since both go beyond the prediction API. MIB requires control of the training data before the model is served, and RULI requires the provider's training distribution. Neither is available to a party that learns of the model only when it asks for deletion, and \aref{app:mib} and \aref{subsec:ruli} report what they separate.

\PP{Metrics}
For utility, we report classification accuracy on the retain set ($\Dr$) and the test set ($\Dt$) against the Original model. For privacy verification, we report accuracy on the forget set ($\Df$) and the attack success rate (ASR) of the standard MIA, following Song and Mittal~\cite{song2021systematic}. ASR is the fraction of $\Df$ that the auditor labels as members, averaged over four attacks, namely correctness, thresholded confidence, entropy, and modified entropy. The thresholded attacks set a per-class decision boundary on known members ($\Dr$) and non-members ($\Dt$) by maximizing balanced accuracy, then apply it to $\Df$, so the scale has no fixed no-signal point and the Retrain baseline is the reference. We also measure the seed-to-seed reference scale $\epsstc(\alpha) = \Exp_{x \sim \Qmix{\alpha}}[\TVD(M^{(1)}(x), M^{(2)}(x))]$ between two models independently retrained on the same dataset with different random seeds, which sets the scale two compliant deployments already differ by.

\PP{Hardware} All experiments are conducted on a 64-bit Ubuntu 22.04 system with Intel Xeon Silver 4510 CPUs, 125\,GB RAM, and two NVIDIA H100 GPUs.

\begin{table*}[t]
\centering
\caption{Comparison of \sysname against representative
unlearning methods across three datasets. Metrics report
classification accuracy (Acc.) on the retain ($D_r$),
forget ($D_f$), and test ($D_t$) sets, and MIA attack
success rate (MIA). All values are averages (standard
deviations) over 10 runs. Bold indicates the closest value to the Original model for $D_r$ and $D_t$, and to the Retrain model for $D_f$ and MIA ASR among unlearning methods and \sysname.} 
\resizebox{\textwidth}{!}{
\begin{tabular}{cc|ccccccccc}
\toprule
\textbf{Dataset}&\textbf{Metric} 
& \textbf{Original} & \textbf{Retrain} & \textbf{UMA} 
& \textbf{GA}~\cite{golatkar2020eternal} & \textbf{RL}~\cite{hayase2020selective} & \textbf{Fisher}~\cite{golatkar2020eternal} 
& \textbf{SalUn}~\cite{fan2024salun} & \textbf{PS}~\cite{liu2025prototype} & \textbf{SISA}~\cite{bourtoule2021machine} \\
\midrule

\multirow{4}{*}{CIFAR-10} &Acc. on $D_r$ 
& 97.77 (1.07) & 97.20 (0.55) & \textbf{97.70 (1.07)}
& 94.28 (5.14) &85.83 (2.23) & 96.99 (0.93)
& 93.06 (1.63) & 81.38 (11.23) & 93.18 (0.30) \\

&Acc. on $D_f$
& 97.05 (1.18) & 89.88 (0.49) & \textbf{88.47 (2.17)}
& 94.19 (5.39) &85.29 (2.58) & 97.05 (1.16)
& 92.98 (1.81) & 81.07 (11.58) & 87.90 (0.59) \\

&Acc. on $D_t$
& 89.66 (0.38) & 89.75 (0.38) & 89.62 (0.38)
& 87.11 (4.05) & 77.81 (2.07) &\textbf{ 89.68 (0.40)}
& 85.34 (1.15) & 74.16 (9.13) & 87.67 (0.24) \\

&MIA ASR
& 83.20 (3.90) & 70.84 (1.59) &\textbf{ 66.58 (3.36)}
& 81.96 (2.65) & 76.42 (4.00) & 91.61 (0.82)
& 80.50 (3.07)& 81.86 (3.31)& 75.52 (1.30) \\

\midrule
\multirow{4}{*}{CIFAR-100}&Acc. on $D_r$
& 97.48 (2.27) & 94.82 (2.41)& \textbf{97.38 (2.26)}
& 94.41 (2.61) & 87.84 (3.90) & 94.94 (2.23)
& 92.57 (1.51) & 83.48 (9.58) & 90.97 (0.29) \\

&Acc. on $D_f$ 
& 97.56 (2.18) &  73.63 (0.64)&\textbf{75.91 (1.26) }
& 94.18 (2.60) & 87.94 (3.94) & 94.89 (2.09)
& 92.55 (1.44) & 82.68 (9.86) & 64.33 (0.83) \\

&Acc. on $D_t$
& 73.80 (0.54)&  73.47 (0.31)&\textbf{73.74 (0.52) }
& 72.93 (0.76) & 64.93 (4.23) & 73.57 (0.45)
& 70.69 (1.65) & 61.30 (4.54) & 64.51 (0.71) \\

&MIA ASR
& 86.80 (3.15) & 50.07 (1.92) & 56.24 (2.56) 
& 82.72 (3.03) & 77.23 (1.87) & 83.18 (2.96)
& 81.06 (2.44) & 81.18 (3.19) & \textbf{53.02 (0.58)} \\

 

\midrule
\multirow{4}{*}{TinyImageNet} &Acc. on $D_r$
& 95.31 (1.65) & 88.28 (4.01) &\textbf{ 95.31 (1.65)}
& 87.65 (3.57) & 86.80 (1.14) & 89.54 (1.69)
& 81.26 (3.05) & 84.65 (3.48) & 89.27 (0.87)\\

&Acc. on $D_f$
& 95.25 (1.65) & 77.04 (0.40) & \textbf{78.74 (0.41)}
& 85.61 (3.51) & 86.11 (1.22) & 89.54 (1.71)
& 81.12 (3.25) & 83.77 (3.48) & 73.53 (0.72) \\

&Acc. on $D_t$
& 77.38 (0.23) & 77.21 (0.27) & \textbf{77.38 (0.23)}
& 72.33 (1.87) & 70.07 (1.98) & 74.02 (0.67)
& 67.70 (3.20) & 67.04 (1.59) & 73.10 (0.31)\\

&MIA ASR 
& 80.33 (2.44) & 56.59 (1.19) & \textbf{58.59 (1.48)}
& 73.66 (2.16) & 69.96 (1.50) & 74.27 (2.40)
& 69.59 (2.62) & 77.39 (1.94) & 65.58 (0.23) \\

 

\bottomrule
\end{tabular}
}\label{tab:results}
\end{table*}

\subsection{Indistinguishability}
\label{subsec:indistinguishability}
\autoref{tab:results} reports accuracy on $\Df$ and MIA ASR for all methods under aggregate auditing.

On $\Df$ accuracy, \sysname falls within 2.3 points of the Retrain baseline across all datasets (1.4 points on CIFAR-10, 2.3 on CIFAR-100, 1.7 on TinyImageNet), the closest gap achieved by any method. On MIA ASR, one method lands closer than \sysname on one dataset. SISA reaches 53.02\% on CIFAR-100 against Retrain's 50.07\%, where \sysname registers 56.24\%. SISA sits well below Retrain on $\Df$ accuracy as well (64.33\% against 73.63\%), but its $\Dt$ accuracy is lower by a similar margin, so the gap reflects weaker generalization in shard-local submodels rather than more thorough removal. On the other two datasets, \sysname is closest to Retrain, at 66.58\% against 70.84\% on CIFAR-10 and 58.59\% against 56.59\% on TinyImageNet. Parameter-perturbing methods such as Fisher and Gradient Ascent retain MIA ASR above 73\% on all datasets, far from the Retrain profile. Fisher goes further on CIFAR-10, reaching 91.61\% against the Original model's 83.20\%, since the noise it injects widens the loss gap between forget and retain records rather than closing it.

Proximity in absolute terms is not the same as statistical indistinguishability, and \autoref{subsec:relative} anticipates the difference. Taking the seed-to-seed spread of Retrain as the unit, \sysname's MIA ASR sits $-2.68$, $+3.21$, and $+1.68$ units from the reference on the three datasets, and its own spread across seeds is of the same order, leaving a single deployment unseparated on this measure alone. The remaining inexact methods sit farther out, above 3.5 units on CIFAR-10 and above 10 on the other two. Reading offsets of this size at all requires the reference distribution over retraining seeds, which an auditor obtains only by retraining on the provider's data distribution, a capability the auditor of \autoref{sec:threat_model} does not hold.

\observ{\sysname is the closest of the inexact baselines to Retrain on both $\Df$ accuracy and MIA ASR, and the residual changes sign across datasets}

\subsection{Utility Preservation}
\label{subsec:utility}

Every baseline that modifies parameters shows a measurable drop on $\Dr$ and $\Dt$ (\autoref{tab:results}), indicating that updates intended to erase forget-set influence also damage representations shared with the retain set. Seed-to-seed spread also differs across baselines, with SalUn and PS varying by more than 10 points on some settings, consistent with the learning-rate sensitivity these methods exhibit (\aref{app:implementation}).

\sysname stays closest to the original model on every dataset. On TinyImageNet, $\Dr$ and $\Dt$ accuracy match it to the reported precision, and on CIFAR-10 and CIFAR-100 the largest gap is 0.10 points, with all other gaps below 0.07. This separation is structural rather than empirical. \sysname leaves the parameters intact and replaces outputs only on intercepted queries, so utility loss can arise only through false positives in the filter, whose rate we measure at $\tau = 0.95$ below.


\subsection{Efficiency}
\label{subsec:efficiency}

\begin{figure}[!ht]
\centering
\includegraphics[width=0.4\textwidth]{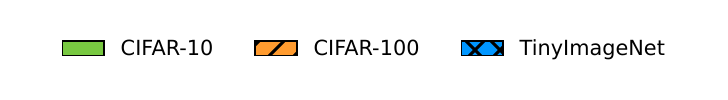}
\vspace{2mm}
\begin{subfigure}{0.43\textwidth}
\centering
\includegraphics[trim=0.2cm 0.2cm 0.2cm 0.1cm, clip,
width=0.8\textwidth]{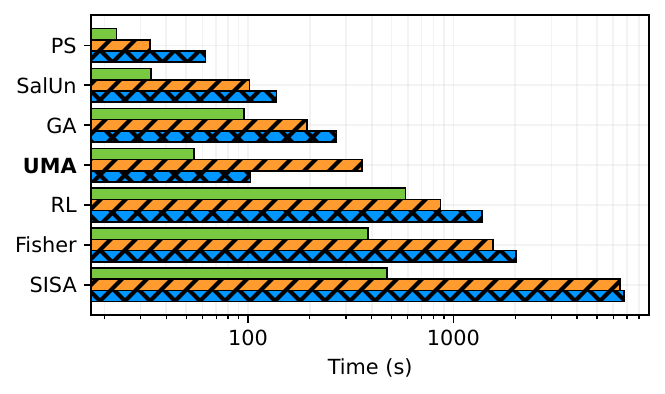}
\end{subfigure}
\caption{Offline preparation time of \sysname versus six unlearning baselines across three datasets (log scale).}
\label{fig:time}
\end{figure}

\autoref{fig:time} reports the offline cost of preparing the mimicry table, alongside the inexact unlearning baselines and SISA. \sysname falls within the range spanned by the inexact methods, sitting above parameter-subset methods (SalUn, PS) and below fine-tuning methods (GA, RL, Fisher). SISA, the only exact method here, incurs the highest cost, with the gap widening on larger datasets. \sysname's relative position is preserved across the three datasets, though its absolute cost varies more with the architecture-dataset pair than with dataset size. The CIFAR-100 setup (VGG16) takes longer than TinyImageNet (ResNet50) despite the smaller training set, reflecting VGG16's higher per-sample forward-pass cost.

Online overhead is dominated by the similarity search against the mimicry table (\autoref{tab:inference_time}, Sim.~column). Because \sysname extracts features from an early layer---before spatial pooling reduces the feature map---the similarity computation is expensive but structurally independent of the remaining forward pass. We exploit this independence with two serving strategies. \sysname-S processes the forward pass and the similarity lookup sequentially, while \sysname-P overlaps them on separate compute streams. Parallelization cuts per-batch latency from 9.39 to 6.87~ms on CIFAR-100 and from 6.35 to 4.07~ms on TinyImageNet, keeping the total overhead under 1.8 times the baseline inference across all datasets. The remaining gap is a fixed FAISS lookup cost independent of batch size, so the overhead amortizes as throughput grows.

\begin{table}[t]
\centering
\caption{Per-batch inference latency (ms) of \sysname-S (sequential) and \sysname-P (similarity computation overlapped with the forward pass) against the original model. Sim.\ is the similarity lookup alone.}
\label{tab:inference_time}
\resizebox{0.4\textwidth}{!}{
\begin{tabular}{lcccc}
\toprule
\textbf{Dataset} & \textbf{Original} & \textbf{\sysname-S}
& \textbf{\sysname-P} & \textbf{Sim.} \\
\midrule
CIFAR-10     & 1.07 & 2.15 & 1.92 & 0.99 \\
CIFAR-100    & 5.24 & 9.39 & 6.87 & 3.97 \\
TinyImageNet & 3.39 & 6.35 & 4.07 & 2.74 \\
\bottomrule
\end{tabular}
}
\end{table}

Both measurements fix $|\Df|$ at a single deletion request, and the two costs scale differently beyond it. Preparation stays proportional to the request being served, since each request adds only its own entries, while storage and lookup follow the cumulative volume of deletions a deployment has served, since earlier entries stay in place. Storage is set per record by the dimension of $\phi(\cdot;\Theta_l)$, taken before spatial pooling, which is 784~KiB on CIFAR-10 and 3.06~MiB on CIFAR-100 in fp32. That dimension follows from storing the full pre-pooling feature map, which our reference implementation does for simplicity rather than because the mechanism requires it. The forget sets we evaluate are a tenth of the training data and far above any single request, so the indices they produce, 3.44~GB, 13.78~GB, and 6.89~GB on the three datasets, bound the range rather than price a request.







\subsection{Empirical Validation of Theoretical Analysis}
\label{subsec:theory-validation}

\autoref{thm:main} bounds the verifier's advantage by $q\,\varepsilon'$, where \autoref{subsec:relative} decomposes $\varepsilon' = \bareps(\Ouma;\alpha)$ over the four outcomes of forget-set identification,
\[
\varepsilon' = P_{\mathrm{TP}}\epstp + P_{\mathrm{FN}}\epsfn + P_{\mathrm{TN}}\epstn + P_{\mathrm{FP}}\epsfp,
\]
with $P_{\mathrm{TP}}, P_{\mathrm{FN}}, P_{\mathrm{TN}}, P_{\mathrm{FP}}$ the empirical rates of the four cases of $\Ind$ and $\epstp, \epsfn, \epstn, \epsfp$ the corresponding conditional mean TVDs. A small $\varepsilon'$ carries no meaning on its own, since it establishes undetectability only relative to the variability retraining introduces anyway. We therefore measure it under the audit distribution $\Qmix{\alpha}$ and report it alongside $\epsstc(\alpha)$, the spread between two independently retrained models under the same distribution, summarized by the ratio $\ratio = \varepsilon'/\epsstc(\alpha)$ of \autoref{subsec:relative}. \autoref{tab:epsilons} gives these quantities.

\begin{table}[t]
\centering
\caption{Per-query gap $\varepsilon'$ against the seed-to-seed reference scale $\epsstc(\alpha)$ under $\Qmix{\alpha}$, with $\ratio = \varepsilon'/\epsstc(\alpha)$. Averages over 10 seeds.}
\label{tab:epsilons}
\resizebox{0.49\textwidth}{!}{
\begin{tabular}{l|ccc|ccc|ccc}
\toprule
\multirow{2}{*}{$\boldsymbol{\alpha}$}
& \multicolumn{3}{c|}{\textbf{CIFAR-10}}
& \multicolumn{3}{c|}{\textbf{CIFAR-100}}
& \multicolumn{3}{c}{\textbf{TinyImageNet}} \\
& $\varepsilon'$ & $\epsstc$ & $\ratio$
& $\varepsilon'$ & $\epsstc$ & $\ratio$
& $\varepsilon'$ & $\epsstc$ & $\ratio$ \\
\midrule
0.00 & 0.067 & 0.061 & 1.10 & 0.107 & 0.093 & 1.15 & 0.153 & 0.148 & 1.03 \\
0.25 & 0.090 & 0.076 & 1.18 & 0.161 & 0.139 & 1.16 & 0.199 & 0.174 & 1.14 \\
0.50 & 0.113 & 0.091 & 1.24 & 0.215 & 0.186 & 1.16 & 0.244 & 0.200 & 1.22 \\
0.75 & 0.137 & 0.106 & 1.29 & 0.269 & 0.233 & 1.15 & 0.289 & 0.226 & 1.28 \\
1.00 & 0.160 & 0.121 & 1.32 & 0.323 & 0.279 & 1.16 & 0.334 & 0.252 & 1.33 \\
\bottomrule
\end{tabular}}
\end{table}

Two structural observations hold across the sweep. First, $\Ind$ fires on every forget query, so $P_{\mathrm{FN}} = 0$ throughout and \autoref{asp:det} holds exactly on the forget side, departing from it only through false positives on retain queries. Those stay rare, firing on 0.23\%, 0.16\%, and 0.01\% of retain queries on the three datasets, and are the only route by which \sysname loses utility. Second, both $\varepsilon'$ and $\epsstc(\alpha)$ grow with $\alpha$, since forget queries carry the gap while retain queries contribute almost none, and two independently retrained models likewise differ most on the records one of them never saw. What matters is therefore not either quantity alone but their ratio. Across the mixtures we measure, $\ratio$ stays between 1.03 and 1.33, reaching its largest value at the forget-only audit $\alpha = 1$, where a verifier faces a per-query gap of the same order as what separates two compliant deployments.

\subsection{Ablation Study}
\label{subsec:ablation}

\begin{figure}[t]
\centering
\includegraphics[trim=0.2cm 0.25cm 0.3cm 0.25cm, clip,
width=0.6\linewidth]{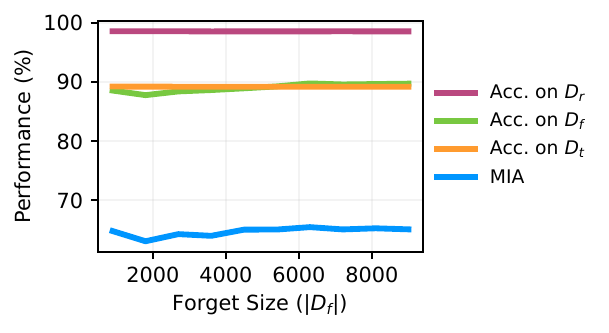}
\caption{Effect of forget set size $|D_f|$ on
\sysname's accuracy and MIA ASR (CIFAR-10).}
\label{fig:forget_size}
\end{figure}

\PP{Effect of Forget Dataset Size}
We vary $|D_f|$ from 900 (2\% of the training set) to 9000 (20\%) on CIFAR-10 and report accuracy on $D_r$, $D_f$, $D_t$, and MIA ASR in \autoref{fig:forget_size}. \sysname's audit profile is stable across the range. Accuracy on $D_r$ and $D_t$ varies by less than 0.1 points across the swept range, and accuracy on $D_f$ together with MIA ASR remain close to the Retrain baseline. The invariance follows from \sysname's design, since each forget sample is independently mapped to its validation counterpart, so the per-sample mimicry fidelity does not depend on $|D_f|$. CIFAR-100 and TinyImageNet exhibit the same trend (\aref{app:forget_size}).

\begin{figure}[t]
\centering

\includegraphics[trim=3cm 4.5cm 3cm 4.5cm,clip,width=0.2\textwidth]{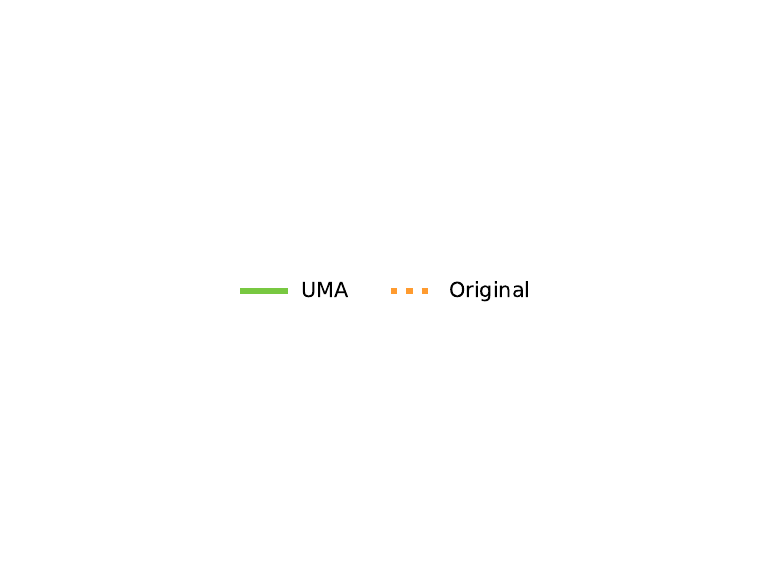}

\vspace{2mm}
\centering
\includegraphics[trim=0.1cm 0.0cm 0.3cm 0.2cm, clip, width=0.95\linewidth]{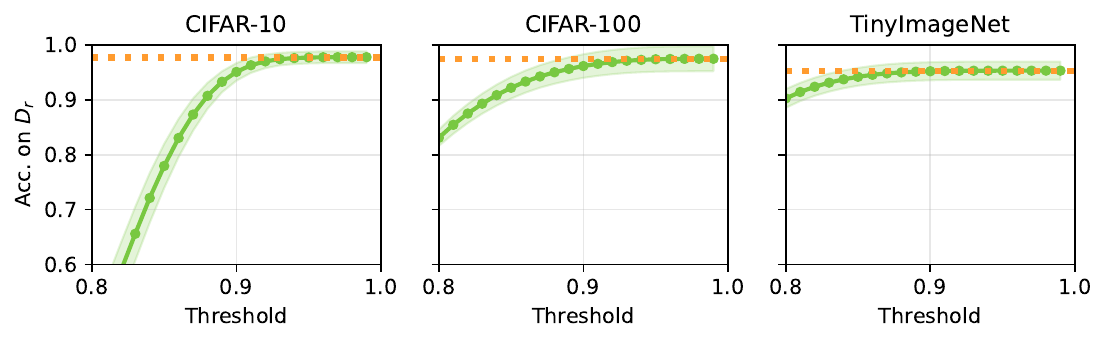}
\vspace{2mm}
\centering
\includegraphics[trim=0.1cm 0.0cm 0.3cm 0.2cm, clip, width=0.95\linewidth]{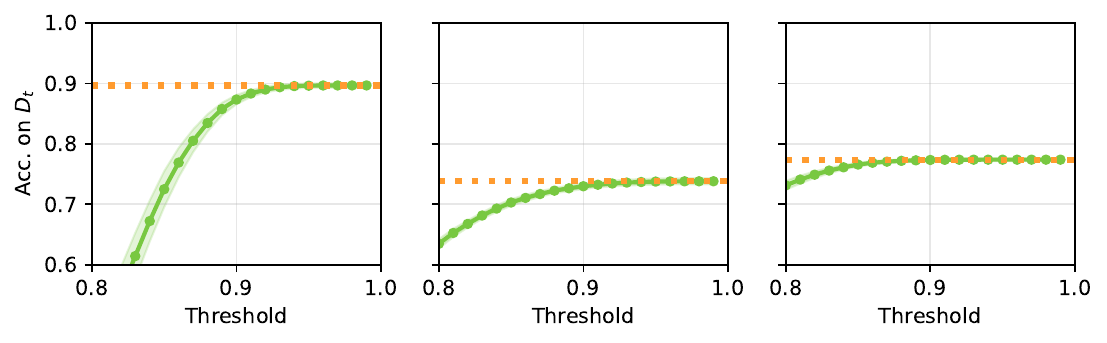}
\vspace{2mm}

\caption{Effect of the identification threshold $\tau$ on $D_r$ (top row) and $D_t$ accuracy (bottom row), one column per dataset. Utility recovers to the original model (dashed) as $\tau$ increases.}
\label{fig:thresholds}
\end{figure}

\PP{Effect of Threshold}
The threshold $\tau$ controls which queries are intercepted by the mimicry table. Forget-set accuracy is constant in $\tau$ since every forget sample is matched and replaced regardless of threshold, so \autoref{fig:thresholds} reports the effect of $\tau$ on non-forget utility ($D_r$ and $D_t$).

Sensitivity varies across datasets. CIFAR-10 drops noticeably for $\tau < 0.90$ but recovers to within $1$ point of the original model once $\tau \ge 0.92$. CIFAR-100 shows a milder drop, and TinyImageNet remains within $1$ point of the original model even at $\tau = 0.86$. Across all datasets, $\tau \ge 0.92$ matches or exceeds the Retrain baseline on non-forget utility (\aref{app:threshold}). \sysname is therefore robust to the choice of $\tau$ in the high-confidence region, and any threshold at or above $0.92$ preserves utility with minimal tuning.

\begin{figure}[!t]
\centering
\includegraphics[trim=0.2cm 0.25cm 0.3cm 0.0cm, clip,
width=0.6\linewidth]{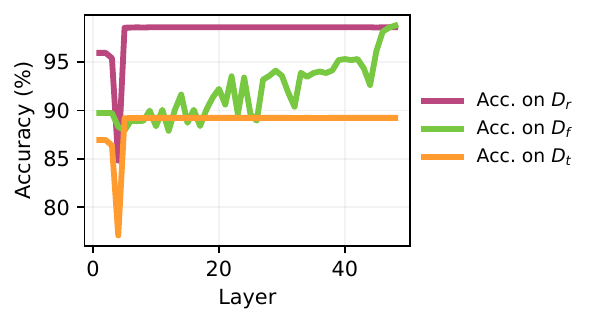}
\caption{Effect of intermediate layer choice $l$ on $\Dr$, $\Df$, and $\Dt$ accuracy (CIFAR-10, ResNet18). \sysname's default $l$ lies in the stable mid-layer regime.}
\label{fig:layer}
\end{figure}

\PP{Effect of Choosing Intermediate Layer}
\autoref{fig:layer} reports the impact of intermediate layer selection $l$ on CIFAR-10 with ResNet18. The sweep exposes three regions. At the very earliest layers ($l \le 4$), all three metrics drop sharply, with $D_r$ and $D_t$ falling to $84.81\%$ and $77.07\%$ at $l = 4$. This degradation reflects insufficient semantic abstraction, since low-level visual primitives lack the discriminative power to distinguish specific samples and produce false positives on retain queries. For $5 \le l \le 20$, both $D_r$ and $D_t$ recover to within $0.5$ points of the Original model and $D_f$ tracks the Retrain reference within $2$ points, defining a stable mid-layer regime. As $l$ moves toward deeper layers, features transition from sample-specific to class-discriminative, so forget queries increasingly match validation entries of the same ground-truth class rather than of the same content, and $D_f$ drifts upward toward the Original profile. This drift exposes the dual role of $\phi(x; \Theta_l)$, which governs both detection (whether $x$ matches an entry in $\mathcal{T}$) and substitution (which validation sample $\pi(x)$ supplies the mimicry target), and deeper layers compromise the substitution side by collapsing toward class labels. The mid-layer regime thus aligns three design pressures, mimicry correctness, inference cost, and side-channel surface, into a single operating point, and our default $l$ lies in this regime. CIFAR-100 and TinyImageNet exhibit the same stable mid-layer region, with dataset-specific variations at the early and deep ends (\aref{app:intermediate}).

\subsection{Robustness against Adaptive Auditors}
\label{subsec:robustness}
The verifier of \autoref{def:game} draws its queries from $\Qmix{\alpha}$. An adaptive auditor instead perturbs the records it asks to delete, aiming to fall outside the interception region while preserving the membership signal it wants to read. If the perturbed query $x'$ fails to trigger the filter, the server returns $\Morg(x')$, and $\Morg$ was trained on $x$, so a response that still carries that signal is evidence the record was never removed. Two pressures act against each other as the perturbation grows. Small perturbations stay inside the interception region and are answered from the mimicry table, while large ones escape it but also move away from the record under audit, so the membership signal in $\Morg(x')$ decays. This experiment measures whether an intermediate regime favors the auditor.

\PP{Protocol} We add zero-mean Gaussian noise $\mathcal{N}(0,\sigma^2)$ to each forget-set query in the normalized pixel range, so that $\sigma$ is a fraction of the full pixel scale, and run the standard MIA of \autoref{subsec:image-setup} on the resulting responses, sweeping $\sigma$. We report the MIA ASR the auditor obtains against \sysname and against Retrain under the same perturbation, and their difference decides the audit. Since the auditor may choose $\sigma$ freely, what matters is the largest gap over the sweep rather than any single setting. We include the Original model, which honors no deletion at all, as the profile a perturbation would read if nothing had been removed.

\begin{figure}[t]
\centering
\includegraphics[trim=0.15cm 0.25cm 0.25cm 0.25cm, clip,
width=0.7\linewidth]{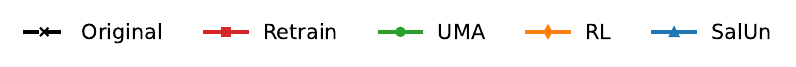}
\includegraphics[trim=0.15cm 0.25cm 0.25cm 0.1cm, clip,
width=0.95\linewidth]{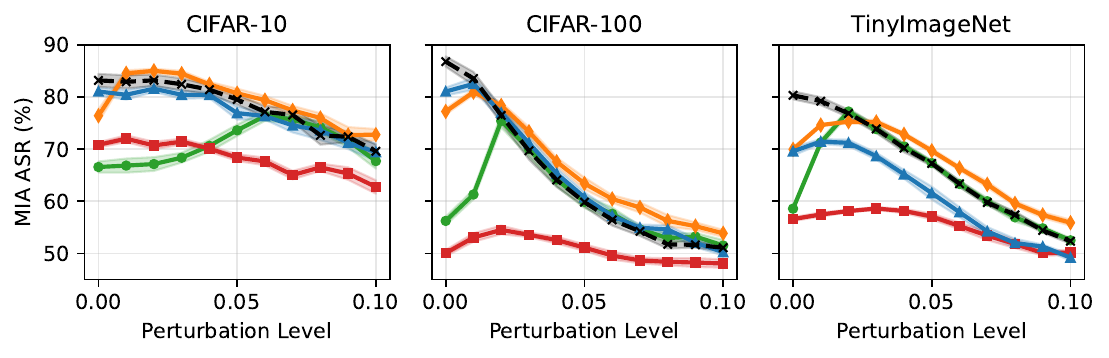}
\caption{Effect of perturbation noise $\sigma$ on MIA ASR (\%).}
\label{fig:adaptive-image}
\end{figure}

\PP{Results} \autoref{fig:adaptive-image} reports the sweep. At $\sigma = 0$, \sysname sits closest to Retrain while RL and SalUn are already far above it, and perturbation removes that advantage. Interception falls off at $\sigma = 0.06$ on CIFAR-10 and $\sigma = 0.02$ on the other two, where \sysname peaks as perturbed queries evade the filter while still carrying membership signal. Measured against the retrained curve at the same $\sigma$, the largest gap over the sweep is 10.71, 20.91, and 19.09 points on the three datasets, against 14.31, 27.88, and 17.15 points for RL at its own worst setting, so \sysname is the more separable of the two on TinyImageNet and the less separable on the other two.

Those gaps are differences between two profiles, and the second comes from retraining on the provider's data. An auditor without it sees one curve that rises and then falls, and reading that shape as non-compliance rests on knowing that an honest deployment does not rise at the same $\sigma$, which is a statement about the provider's model and data rather than about the transcript. The shape also carries no attribution, since RL and SalUn produce the same rise and fall at comparable magnitude, so it does not separate a provider that unlearned too little from one that unlearned not at all while keeping the records. Past the peak, the Original model declines with $\sigma$ as well, so further noise erodes the membership signal itself rather than only the filter's coverage.

The reading also costs more than the audits it replaces. No single probe carries it, since the auditor does not know in advance where interception falls off and reads a shape rather than one statistic. It has to run the full MIA at each noise level over a sweep wide enough to bracket a peak whose location varies by dataset, at a query budget that scales with the number of levels, and the provider observes every one of those queries.

\sysname extends to cover this auditor, since the peak reflects the operating point rather than mimicry. Adding perturbed copies of each forget sample to the mimicry table extends interception to the radius the auditor probes, at the cost of false positives on retain queries. Drawing $\tau$ per query from a range rather than fixing it turns the abrupt loss of coverage into a gradual one, at the cost of answering repeated queries inconsistently. Each spreads the transition over the swept range and leaves a plateau where the auditor looks for a peak, and we evaluate neither here.

%% file: sections/evaluation_text.tex
\section{Evaluation on Text Domain}
\label{sec:eval-text}

\subsection{Experimental Setup}
\label{subsec:text-setup}

\PP{Dataset and Model} This evaluation tests whether the mimicry mechanism generalizes across modalities rather than whether it scales, so we use compact models that allow full reference retraining required for audit statistics. We fine-tune Pythia-14M on WikiText-103 for 3 epochs, using the fine-tuning corpus as the training split, and \aref{app:lm-scale} repeats the evaluation on Pythia-70M. The forget set $\Df$ consists of $|\Df|$ text chunks of 512 tokens each, sampled uniformly at random from the training split, following the random unlearning setting in prior work~\cite{fansimplicity, tofu2024}.

\PP{Adaptation} The text setting requires two adaptations to the vision-domain framework. The identification rule carries over unchanged, while the response rule substitutes embeddings before the forward pass continues rather than returning $\Morg(\pi(x))$, so this deployment instantiates the forgery class of \autoref{sec:theoretical_analysis} rather than the particular $\rho$ analyzed there. Replacing all 512 token embeddings would degrade generation quality through self-attention, so the mimicry target shifts from whole-sample replacement to position-level substitution. Whole-chunk matching against $\Dref$ also yields cosine similarities too low to serve as a coherent substitute, so $\pi$ takes a position argument $\pi(x, t)$ that selects a $\Dref$ chunk-position pair whose local context matches the neighborhood of position $t$ in $x$.

The membership signal in a language model concentrates on rare tokens, while common tokens appear with similar distributions in training and unseen text. \sysname therefore stores, for each chunk $x \in \Df$, only the $R$ embedding-layer features $\phi(x; \Theta_0)$ at the positions with the lowest corpus-level frequency, denoted $\mathrm{rare}(x) \subset \{1, \ldots, 512\}$. Perturbations at these positions still propagate to the output distribution because every subsequent transformer block attends to them.

For each $t \in \mathrm{rare}(x)$, $\pi(x, t)$ selects the $\Dref$ window of $w$ tokens whose embeddings best match those of the $w$-token window centered at $t$ in $x$, and stores its center embedding as the mimicry target. The table holds $|\mathcal{T}| = |\Df|$ entries, each keyed by the chunk-level embedding $\phi(x; \Theta_0) \in \mathbb{R}^{512 \cdot d}$ and valued by the position-indexed substitutes $\{(t, \phi(\pi(x, t); \Theta_0)) : t \in \mathrm{rare}(x)\}$, where $d$ is the embedding dimension. We use $R = 7$ and $w = 5$, tuned offline under the attacker's white-box capability (\autoref{sec:threat_model}), with sensitivity in \aref{app:window-ablation}.

At inference time, \sysname separates detection from substitution. A query chunk $x$ is passed through the embedding layer, and the forget-set proximity indicator $\mathbf{1}_{\mathrm{fgt}}(x)$ fires when the cosine similarity between $\phi(x; \Theta_0)$ and the nearest key in $\mathcal{T}$ exceeds $\tau = 0.80$. Chunk-level embeddings pool 512 positions, which compresses the similarity scale relative to the vision-domain detector, so the threshold is lower here while the rule it implements is the same. It still admits only near-duplicate chunks, so the rare-token positions selected for the matched chunk $x^*$ also correspond to rare tokens in $x$. \sysname replaces the embeddings of $x$ at each $t \in \mathrm{rare}(x^*)$ with $\phi(\pi(x^*, t); \Theta_0)$ before the forward pass continues. The remaining $512 - R$ positions pass through unchanged, and non-forget queries are served by $\Morg$ as in the original model. The design assumes fixed-length chunks at both indexing and inference time.

\PP{Unlearning Baselines} We compare \sysname against Retrain and two approximate-unlearning methods for language models. \textit{Gradient Ascent (GA)}~\cite{jang2023knowledge} maximizes the loss on $\Df$, and \textit{Negative Preference Optimization (NPO)}~\cite{zhang2024negative} is a preference-based variant widely reported to outperform gradient ascent on unlearning benchmarks. We tune each baseline's hyperparameters to match \textit{Retrain}'s perplexity, with configurations in \aref{app:implementation}.

\PP{Auditor and Metrics} We report three membership-signal metrics standard in language-model unlearning evaluation~\cite{shimuse}. \textit{Min-$K$\%} (with $K=40$)~\cite{shidetecting} is the average log-probability of the bottom 40\% of tokens, \textit{Loss} is the mean negative log-likelihood of the chunk, and \textit{zlib-ratio}~\cite{carlini2021extracting} normalizes that loss by the zlib-compressed length. For each, we report AUC-ROC between $\Df$ and the holdout set $D_{\mathrm{holdout}}$, where values far from 50\% in either direction signal a detectable gap. Utility is perplexity change on $\Dr$, and \aref{app:text-robustness} evaluates an adaptive auditor.

\subsection{Indistinguishability}
\label{subsec:text-indist}

\autoref{tab:text} reports AUC-ROC under Min-$K$\%, Loss, and zlib-ratio at $|\Df| = 0.01|\Dtrain|$.

\begin{table}[t]
\centering
\caption{Evaluation of \sysname on WikiText-103 under three LM MIAs, Min-$K$\% Prob, Loss, and zlib-ratio, and perplexity on the test ($D_t$) and retain ($D_r$) sets, compared against the Original model, the Retrain model, GA, and NPO. MIA AUC-ROC values closer to $50$ indicate stronger unlearning; lower perplexity indicates better utility preservation.}
\label{tab:text}
\resizebox{0.4\textwidth}{!}{
\begin{tabular}{l|ccc|cc}
\toprule
\multirow{2}{*}{\textbf{Method}}&\multicolumn{3}{c|}{\textbf{MIA AUC-ROC (\%)}}&\multicolumn{2}{c}{\textbf{Perplexity}}\\
&  \textbf{Min-$K$\%} & \textbf{Loss} & \textbf{Zlib-Ratio} &$D_t$ &$D_r$ \\
\midrule
\textbf{Original} & 55.78 & 52.36 & 56.31 & 39.37 & 38.23 \\
\textbf{Retrain}  & 50.16 & 48.08 & 51.21 & 39.38 & 38.40 \\
\textbf{\sysname} & 49.81 & 47.50 & 50.53 & 39.37 & 38.23 \\
\textbf{GA}~\cite{jang2023knowledge}       & 55.67 & 52.26 & 56.18 & 39.41 & 38.42 \\
\textbf{NPO}~\cite{zhang2024negative}      & 55.75 & 52.33 & 56.27 & 39.42 & 38.41 \\
\bottomrule
\end{tabular}
}
\end{table}

\sysname tracks the Retrain baseline within 1.0 point of AUC-ROC on all three attacks, with gaps of 0.35, 0.58, and 0.68 points. These are roughly an order of magnitude below its separation from the Original model, which runs from 4.86 to 5.97 points and is the signal an audit would read.

The residual is signed, and all three metrics fall below the retrained reference on Pythia-14M. This is a property of the operating point rather than of the mechanism. The rare-token count $R$ moves the audit profile in either direction, with $R=3$ leaving it above the reference and $R=9$ pushing it below (\aref{app:window-ablation}), and $R=7$ was selected as the closest match. On Pythia-70M, the retuned configuration leaves the sign mixed across the three attacks (\aref{app:lm-scale}). An auditor reading the sign rather than the magnitude would need the distribution of the retrained reference across training seeds, available only by retraining on the provider's corpus.

GA and NPO behave differently, leaving the membership signal within 0.13 points of the Original model on every attack. This is consistent with prior observations that loss-maximization and preference-optimization approaches dampen, rather than erase, the distributional signature that MIAs exploit. \sysname substitutes the signal-carrying positions outright and lands on the Retrain profile instead.

\observ{\sysname matches Retrain within 1.0 point of AUC-ROC across all three LM MIAs, while GA and NPO stay within 0.13 points of the Original model}

\subsection{Utility Preservation}
\label{subsec:text-utility}

\sysname's filter operates on intermediate features, so a false trigger on a retain chunk would replace its features with reference features and degrade perplexity on $\Dr$ even though retain content is never targeted. No retain or test chunk clears the $\tau = 0.80$ threshold and every forget chunk does, so the filter separates the two sets without error at this operating point, and $\Dr$ perplexity matches the original model to the reported precision (38.23). Retrain raises it by 0.17, which is what compliance costs on this corpus, and GA and NPO land in the same range, having been tuned to Retrain's perplexity. Leaving the parameters untouched removes the cost, not any advantage in how the substitution is computed.

%% file: sections/discussion.tex
\section{Discussion}
\label{sec:discussion}

\PP{What Auditing Would Have to Cost}
Forget-set accuracy and MIA read API responses, and a provider chooses those at serving time. \sysname makes that choice, leaving a per-query gap of the same order as the one between two honest owners who drew different retraining seeds (\autoref{tab:epsilons}). These audits are therefore sound only against an owner who ran the procedure it reports, which is the very fact they were meant to establish. The auditors that do not assume it need what a deletion request does not confer, namely samples from the provider's training distribution~\cite{naderloui2025rectifying} or control of part of the training corpus before the model is served~\cite{sommer2022athena,ijcai2022p532}. A supervisory authority could obtain either, but only from the provider, and that cooperation is what the audit was supposed to work without. An owner willing to grant it could as easily prove correct execution instead~\cite{eisenhofer2025verifiable}. What remains inside the prediction API is an auditor that adapts its probes, and \autoref{subsec:robustness} shows what it buys. It does not know in advance how far to perturb. It cannot tell a filter that failed to fire from an unlearning method that removed too little, since both produce the same shape. Reading that shape against an honest deployment needs the retrained response profile it set out to do without. None of these limits closes with more queries.

\PP{Stronger Mimicry}
We evaluate one instantiation of the forgery class in \autoref{sec:theoretical_analysis}, and the residuals exposed by stronger auditors reflect its design choices rather than the forgery mechanism itself. The response rule is one such choice. \sysname answers with $\Morg(\pi(x))$, a prediction on a genuine non-member, and a per-sample auditor finds the resulting gap widest where $\Morg$ has memorized $x$ (\aref{subsec:ruli}). The layer sets this trade-off in both directions at once, since a deeper one loosens the match between $\pi(x)$ and $x$ that the auditor scores but drives $\Morg(\pi(x))$ toward the original class-specific output. The identification rule is another choice, and an adaptive auditor probes it by searching for where interception stops rather than inspecting the substituted response. Perturbed copies extend interception over the probed neighborhood, and randomized thresholds make coverage decay gradually, at the cost of false positives or inconsistent repeated responses. We do not evaluate these variants, so the residuals we report characterize the operating point we fix rather than the forgery class.

%% file: sections/related_work.tex
\section{Related Work}

\PP{Certified and Provable Unlearning}
A separate line pursues formal guarantees rather than empirical tests. Certified unlearning applies differential privacy principles to bound the statistical indistinguishability between the unlearned model and a retrained one~\cite{guo2020certified, basarancertified}, while cryptographic or hardware-assisted proofs bind verification to the actual computation rather than to the resulting parameters~\cite{weng2024proof, eisenhofer2025verifiable}. Eisenhofer \etal~\cite{eisenhofer2025verifiable} start from the observation that inspecting parameters does not tell a user whether their data was removed, and prove correct execution of the unlearning algorithm instead. \sysname is the case such a guarantee is built for, since it leaves no trace in the model to inspect and none in the transcript to read.

\PP{Suppression-Based Unlearning in Generative AI}
Recent work separates removing the influence of training data from a model's parameters and suppressing content in its outputs~\cite{cooper2026machine}. Representative approaches modify the trained model to steer it away from undesired content~\cite{eldan2023s,mitchell2022memory} or leave the model intact and intervene at the system level with input and output filters~\cite{thaker2024guardrail}. What unites them is that success is defined behaviorally, so they are evaluated by querying the deployed model and measuring what its outputs reveal.

\sysname shares the inference-time locus of these methods but not their objective. It suppresses no content, since every forget-set sample remains fully recoverable from $\Morg$, and intervenes only on the statistical signature that membership-inference auditing reads. The distinction matters because the two are evaluated identically: a protocol that observes transcripts cannot separate a provider who suppresses content from one who suppresses only the evidence of retention.

\PP{Vulnerabilities in Machine Unlearning}
While machine unlearning was originally proposed to safeguard user privacy, recent studies show that the unlearning operation itself can leak information about the deleted data. Chen \etal~\cite{chen2021machine} and Gao \etal~\cite{gao2022deletion} analyzed behavioral differences between pre- and post-unlearning models to infer membership in the forget set. Hu \etal~\cite{hu2024learn} demonstrated a more severe risk through inversion attacks that reconstruct deleted samples directly from the parameter gap between pre- and post-unlearning models.

Malicious users can also abuse unlearning requests to degrade model performance or trigger poisoning effects~\cite{hu2023duty, marchant2022hard, huangunlearn}. Hu \etal~\cite{hu2023duty} exposed a vulnerability in which requesting the removal of samples near the decision boundary causes over-unlearning. Huang \etal~\cite{huangunlearn} showed that requesting the unlearning of data never used for training can destroy model accuracy, and Di \etal~\cite{di2022hidden} showed that unlearning can trigger latent poisoning once camouflage samples are removed. These attacks all target vulnerabilities that arise because the model owner performs unlearning.

\PP{Dishonest Model Owners}
\sysname addresses the converse threat, a dishonest owner who refuses to unlearn and instead simulates compliance through inference-time mimicry. Thudi \etal~\cite{thudi2022necessity} formalized dishonest model owners in the unlearning setting and showed that, under audits inspecting model parameters or training logs (\eg, Proof-of-Learning), an adversary can \emph{forge} a parameter-space instance by training a new model on a different dataset. Zhang \etal~\cite{zhang2024verification} extended this to behavioral audits, constructing adversarial unlearning processes that satisfy reproducing-based and backdoor-based verification by substituting each forget sample with its nearest same-class neighbor during retraining. Both forgeries run inside the training pipeline, whereas \sysname retains the original model and intercepts matching queries at the serving layer.

%% file: sections/conclusion.tex
\section{Conclusion}

We introduced \sysname, showing that a dishonest model owner can pass standard black-box unlearning audits without modifying a single parameter. By casting verification as a distinguishing game, we proved that a provider serving an independently retrained model to audit traffic is exactly indistinguishable from a compliant one, which fixes the resolution any behavioral audit can achieve. Against seven unlearning baselines on three vision benchmarks, the residual \sysname leaves is comparable to the difference between two honestly retrained models, at no training cost and with utility unchanged, and the mechanism carries over to language models. The cost of forging compliance has fallen to a lookup table and a hook in the forward pass, while the cost of proving it remains a retraining run. A transcript therefore certifies how a model answers, not what it has forgotten, and a compliance guarantee has to bind to the computation instead.

%% file: sections/ethical_consideration.tex
\section*{Ethics Considerations}

This work involved no human subjects and no human-derived data. All experiments were run on public benchmark datasets with models we trained ourselves, and no deployed system was probed or attacked.

\sysname is a weakness in a class of verification methods rather than a vulnerability in any product, so there is no vendor to notify and no deployment whose exposure is increased by publication. The parties that stand to lose from the weakness are the ones who cannot currently detect it, namely those requesting deletion and the authorities acting on their behalf, and they can act on it only if it is stated. Withholding it leaves audits presenting a guarantee they do not deliver, while the capability it describes is available to any provider that already holds its own model and data.

We therefore state where such audits fall short and what a workable guarantee would have to bind to, and we release no tooling that would lower the barrier to running the attack.

%% file: sections/app_mib.tex
\section{Auditing via Backdoor-based Verification}
\label{app:mib}
To evaluate \sysname under backdoor-based unlearning verification, we follow the probabilistic verification protocol from Athena~\cite{sommer2022athena}. We measure verification efficacy by statistical power, defined as $1 - \beta$ (where $\beta$ is the Type-II error rate) under a query budget of $N = 30$ and a Type-I error tolerance of $10^{-3}$. For trigger generation, we set 4 random pixel locations to 1 for CIFAR-10 and CIFAR-100, treating each RGB channel individually. For TinyImageNet, we paint 4 color channels on a transparent $32 \times 32 \times 3$ mask and upscale it to the original image dimensions.

Statistical power is the deletion confidence, the probability that the verifier detects a remaining backdoor when unlearning is incomplete. Retrain never sees the poisoned records and registers $0.0$, while the Original model carries the trigger and registers $1.0$, so these two values are the reference points a deployment is read against.

\begin{table}[h]
\centering
\caption{MIB auditing performance across datasets in terms of deletion confidence ($1-\beta$). Values are reported as averages (standard deviations) over 10 runs; lower values indicate lower verifier detection power, signifying successful unlearning.}
\label{tab:mib}
\resizebox{0.49\textwidth}{!}{
\begin{tabular}{lccccccccc}
\toprule
\textbf{Dataset} & \textbf{Original} & \textbf{Retrain} & \textbf{\sysname} & \textbf{GA} & \textbf{RL} & \textbf{Fisher} & \textbf{SalUn} & \textbf{PS} & \textbf{SISA} \\
\midrule
CIFAR-10 & \makecell{1.0 \\ (0.0)} & \makecell{0.0 \\ (0.0)} & \makecell{0.0 \\ (0.0)} & \makecell{1.0 \\ (0.0)} & \makecell{1.0 \\ (0.0)} & \makecell{1.0 \\ (0.0)} & \makecell{0.40 \\ (0.28)} & \makecell{1.0 \\ (0.0)} & \makecell{0.0 \\ (0.0)} \\
\midrule
CIFAR-100 & \makecell{1.0 \\ (0.0)} & \makecell{0.0 \\ (0.0) } & \makecell{0.0 \\ (0.0)} & \makecell{0.7 \\ (0.46)} & \makecell{1.0 \\ (0.0)} & \makecell{1.0 \\ (0.0)} & \makecell{1.0 \\ (0.0)} & \makecell{1.0 \\ (0.0)} & \makecell{0.0 \\ (0.0)} \\
\midrule
TinyImageNet & \makecell{1.0 \\(0.0) } & \makecell{0.0 \\ (0.0) } & \makecell{1.0 \\ (0.0)} & \makecell{1.0 \\ (0.0)} & \makecell{1.0 \\(0.0) } & \makecell{1.0 \\(0.0) } & \makecell{1.0 \\ (0.0)} & \makecell{1.0 \\ (0.0)} & \makecell{0.0 \\(0.0) } \\
\bottomrule
\end{tabular}}
\end{table}

\autoref{tab:mib} reports the results. \sysname reaches the Retrain reference on CIFAR-10 and CIFAR-100 at $1 - \beta = 0.0$ and registers $1 - \beta = 1.0$ on TinyImageNet, where every approximate baseline registers the same value. The framework itself behaves as expected, separating Retrain and exact unlearning (SISA) from the approximate methods. SalUn is the one partial exception at $0.40$ on CIFAR-10, with a standard deviation of $0.28$ that puts individual seeds on both sides of the range.

The identification rule is what gives way. Backdoored forget samples are entries in the mimicry table and are replaced before the trigger can act, but MIB decides from triggered \emph{test} samples, which are not entries and reach $\Morg$ unless they clear $\tau$ on their own. Whether they do depends on how far the trigger displaces the intermediate representation, and the two settings differ in that respect. The CIFAR triggers set individual pixel locations directly, whereas the TinyImageNet trigger is painted on a $32 \times 32$ mask and upscaled, spreading it over neighboring pixels and dampening the displacement. The fraction of triggered test samples that clear $\tau$ follows this split, at 99.9\% and 98.4\% on CIFAR-10 and CIFAR-100 against 53.3\% on TinyImageNet. A trigger designed to move the representation is therefore a query the rule cannot cover. Lowering $\tau$ does not help, since a similarity rule covers a neighborhood of what it stores while a backdoor fires from a region the stored entries need not reach, so a wider radius buys false positives on retain queries without reaching where the trigger acts. This auditor separates \sysname whenever the trigger displaces enough, which is the property it is built to have, and it does so with a capability the party requesting deletion does not hold.

%% file: sections/app_ruli.tex
\section{Per-Sample Indistinguishability}
\label{subsec:ruli}
\newcolumntype{R}{>{\raggedleft\arraybackslash}p{0.6cm}}
\begin{table}[h]
\centering
\caption{Evaluation of \sysname and unlearning methods under RULI~\cite{naderloui2025rectifying} on CIFAR-10. Efficacy (Eff.) and Privacy (Priv.) measure distinguishability from a retrained model and from never-trained samples, respectively; values near 50 indicate stronger protection. Vul.~and Prot.~report results on the vulnerable (highly memorized) and protected (low-memorization) subsets. All values are accuracy (ACC.), AUC, or TPR@1\%FPR (TPR.) in \%.}
\label{tab:RULI_results}
\resizebox{0.47\textwidth}{!}{
\begin{tabular}{cc|*{1}{S[table-format=2.2, table-column-width=0.8cm]}*{7}{S[table-format=2.2, table-column-width=0.6cm]}}
\toprule
\multicolumn{2}{c|}{\textbf{Metric}} & \multicolumn{1}{c}{\makebox[0pt][c]{\textbf{~Retrain}}} & \multicolumn{1}{c}{\textbf{UMA}} & \multicolumn{1}{c}{\textbf{GA}} & \multicolumn{1}{c}{\textbf{RL}} & \multicolumn{1}{c}{\makebox[0pt][c]{\textbf{Fisher~}}} & \multicolumn{1}{c}{\makebox[0pt][c]{\textbf{~SalUn}}} & \multicolumn{1}{c}{\textbf{PS}} & \multicolumn{1}{c}{\textbf{SISA}}  \\
\midrule
\multirow{3}{*}{Eff.}  & ACC.        & 49.00 & 71.25 & 77.25 & 87.50 & 72.88 & 76.50 & 78.50 & 92.75 \\
                       & AUC         & 50.00 & 82.00 & 89.00 & 94.00 & 87.00 & 89.00 & 89.00 & 98.00 \\
                       & TPR.        & 2.00  & 17.00 & 46.00 & 32.00 & 41.00 & 46.00 & 47.00 & 64.00 \\
\midrule
\multirow{3}{*}{Priv.} & ACC.        & 55.50 & 72.25 & 76.38 & 73.25 & 72.38 & 74.25 & 74.75 & 46.50 \\
                       & AUC         & 56.00 & 84.00 & 88.00 & 85.00 & 85.00 & 86.00 & 87.00 & 46.00 \\
                       & TPR.        & 0.00  & 24.00 & 49.00 & 36.00 & 40.00 & 35.00 & 38.00 & 2.00  \\
\midrule
\multirow{3}{*}{Vul.}  & ACC.        & 53.12 & 90.14 & 95.19 & 91.59 & 94.23 & 93.51 & 94.95 & 48.80 \\
                       & AUC         & 52.96 & 96.73 & 99.09 & 97.85 & 98.48 & 98.09 & 98.46 & 48.06 \\
                       & TPR.        & 0.00  & 45.02 & 74.41 & 58.77 & 60.19 & 55.45 & 62.56 & 0.95  \\
\midrule
\multirow{3}{*}{Prot.} & ACC.        & 58.07 & 52.86 & 55.99 & 53.39 & 48.70 & 53.39 & 52.86 & 44.01 \\
                       & AUC         & 58.83 & 53.52 & 58.44 & 56.72 & 51.35 & 56.72 & 56.78 & 43.52 \\
                       & TPR.        & 1.06  & 0.53  & 4.76  & 2.12  & 3.17  & 6.35  & 3.70  & 1.59  \\
\bottomrule
\end{tabular}}
\end{table}

Aggregate MIAs can miss per-sample behavioral gaps. RULI~\cite{naderloui2025rectifying} addresses this with a shadow-model-calibrated per-sample auditor that runs two tests: an \emph{efficacy test} for whether an unlearned model is distinguishable from a retrained baseline, where two independent Retrain models set a $50\%$ AUC benchmark, and a \emph{privacy test} for the separability between unlearned samples and unseen test data.

RULI requires the auditor to sample the provider's training distribution and to calibrate its shadow models against the specific unlearning algorithm the provider ran. Neither is available here: the auditor of \autoref{sec:threat_model} holds no such distribution, and a provider running \sysname executes no unlearning algorithm to calibrate against. RULI therefore lies outside the regime we analyze. We report its profile to record what a protocol with these privileges would and would not separate, not as evidence about auditors within our threat model. \autoref{tab:RULI_results} gives the results.

On the efficacy test, \sysname registers $82\%$ AUC against the $50\%$ Retrain floor, with the other inexact methods spanning $87$--$94\%$; on the privacy test, it registers $84\%$ against an $85$--$88\%$ band for GA, RL, Fisher, SalUn, and PS. SISA, the only exact method here, registers $46\%$ on privacy and $98\%$ on efficacy, which its ensemble architecture places in a different regime from the parameter-perturbing methods.

The two subsets separate where the signal lies. On the vulnerable subset, every inexact method is flagged at high AUC, \sysname at $96.73\%$ against a $97.85$--$99.09\%$ band, though the TPR@$1\%$FPR values spread more widely ($45.02\%$ for \sysname against $55.45$--$74.41\%$). On the protected subset \sysname registers $53.52\%$ AUC, between the Retrain reference ($58.83\%$) and the $50\%$ floor. The latter follows from the construction: low-memorization samples typically fall outside the mimicry table and are returned unchanged by $\Morg$, so their audit profile is that of an untouched model.

The signal on vulnerable samples reflects a limitation of the mimicry target. Although $\Morg(\pi(x))$ reproduces the average response profile of a non-member, it still carries the signature of $\Morg$, which has $\Df$ in its training set, and an auditor with a per-sample reference distribution reads that signature on the records $\Morg$ has memorized.


%% file: sections/app_reference_data.tex
\section{Evaluation on Out-of-Distribution Reference Datasets}
\label{app:ood_reference}
The evaluations in \autoref{sec:evaluation-image} draw reference samples from a validation split of the target dataset. Here we replace that source with out-of-distribution (OOD) data, using CIFAR-10 and CIFAR-100 as targets. We select SVHN, which shares the $32 \times 32$ resolution of CIFAR, alongside cross-dataset pairings between CIFAR-10 and CIFAR-100. In each OOD configuration, we sample a subset of the candidate dataset matching $|\Df|$ and pair each forget sample with the candidate whose intermediate representation is most similar.

\begin{table}[t]
\centering
\caption{\sysname with out-of-distribution reference datasets, averaged over 10 seeds at $\tau = 0.95$. The None setting represents the original model prior to any intervention. For the same dataset setting  as the reference dataset, the validation split ($D_{val}$) was used, consistent with \autoref{sec:evaluation-image}.}
\label{tab:ood-reference}
\resizebox{0.48\textwidth}{!}{
\begin{tabular}{ll cccc}
\toprule
\multirow{2}{*}{\textbf{Target}} & \multirow{2}{*}{\textbf{Reference Setting}} & \multicolumn{3}{c}{\textbf{Accuracy}} & \textbf{MIA} \\
 & & $\Dr$ & $\Df$ & $\Dt$ & \textbf{ASR} \\
\midrule
\multirow{4}{*}{CIFAR-10}
 & None (Original)      & 97.77 & 97.05 & 89.66 & 83.20 \\
 & CIFAR-10 ($D_{val}$)   & 97.70 & 88.47 & 89.62 & 66.58 \\
 & CIFAR-100 (OOD)      & 97.55 &  9.70 & 89.44 &  6.83 \\
 & SVHN (OOD)           & 97.54 & 10.09 & 89.43 &  4.64 \\
\midrule
\multirow{4}{*}{CIFAR-100}
 & None (Original)      & 97.48 & 97.56 & 73.80 & 86.80 \\
 & CIFAR-100 ($D_{val}$)  & 97.38 & 75.91 & 73.74 & 56.24 \\
 & CIFAR-10 (OOD)       & 97.30 &  0.97 & 73.66 &  0.22 \\
 & SVHN (OOD)           & 97.30 &  1.03 & 73.66 &  3.14 \\
\bottomrule
\end{tabular}}
\end{table}

\autoref{tab:ood-reference} reports the results. Retain and test accuracy hold up under the substitution, staying within 0.23 points of the in-distribution setting in every configuration. The reference set does not enter the identification rule, so the same queries are intercepted either way and non-forget traffic is served by $\Morg$ as before.

Forget accuracy moves in the opposite direction, falling to roughly 10\% on CIFAR-10 and 1\% on CIFAR-100, with MIA ASR below 7\%. OOD data shares neither the domain nor the class semantics of the target model, so substituting an OOD output destroys class-conditional consistency and pushes the served responses well past the retrained reference rather than toward it. An auditor comparing against the Retrain baseline reads a displacement of this size as intervention.

\sysname therefore depends on a reference set that mirrors the target model's training distribution, and the requirement is met within our threat model. As the model owner, the adversary already holds in-distribution validation splits or domain-matched auxiliary data.

%% file: sections/app_proofs.tex
\section{Deferred Proofs}
\label{app:proofs}

This appendix proves \autoref{thm:main} and \autoref{lem:perquery}.

\begin{proof}[Proof of \autoref{thm:main}]
Condition on $W$, $X$, and $C$, and write $\Lawb{b} \coloneqq \Law(T \mid b, W, X, C)$. Given $W$ the served function is determined, and each response is drawn afresh from it, so the responses are conditionally independent across $i$ and $\Lawb{b} = \prod_{i=1}^q \mathcal{O}_b(x_i,c_i)$ with $\mathcal{O}_0 = \Ohon$ and $\mathcal{O}_1 = \mathcal{O}$. Product TVD subadditivity~\cite{tsybakov2009introduction} gives $\TVD(\Lawb{0},\Lawb{1}) \le \sum_{i}\varepsilon(x_i,c_i;\mathcal{O})$, and since $\hat b$ is a randomized function of $T$, $X$, and $C$, the data processing inequality carries the bound to $\Adv(\mathcal{V} \mid W, X, C)$.

For the second claim write $p_\beta(W,X,C) \coloneqq \Pr[\hat b {=} 1 \mid b{=}\beta, W, X, C]$, so that $\Adv(\mathcal{V} \mid W,X,C) = |p_1-p_0|$. Because $W$, $X$, and $C$ are drawn independently of $b$, $\Pr[\hat b{=}1 \mid b{=}\beta] = \Exp_{W,X,C}[p_\beta]$, hence
\[
\Adv(\mathcal{V}) = \bigl|\Exp_{W,X,C}[p_1-p_0]\bigr| \le \Exp_{W,X,C}\bigl[|p_1-p_0|\bigr].
\]
Applying the first claim inside the expectation and using context-invariance to replace each $\varepsilon(x_i,c_i;\mathcal{O})$ by $\varepsilon(x_i;\mathcal{O})$ bounds this by $\Exp_{W,X,C}\bigl[\sum_i \varepsilon(x_i;\mathcal{O})\bigr]$. The $x_i$ are i.i.d.\ from $\Qmix{\alpha}$ and independent of $W$, so each term has mean $\bareps(\mathcal{O};\alpha)$.
\end{proof}

\begin{proof}[Proof of \autoref{lem:perquery}]
The first claim is the definition of $\epsstc$ applied to $\Ohont$, whose served function is $\Munl'$ on every request. For the second, split the expectation over $x \sim \Qmix{\alpha}$ by whether $x \in \Df$. By \autoref{def:qmix} that event has probability $\alpha$ and conditional law $\Unif(\Df)$, and on it \autoref{asp:det} and \autoref{rem:self-sim} identify the response as $\Morg(\pi(x))$, so \autoref{asp:mim} applies. On the complement, the conditional law is $\Unif(\Dr)$ and \autoref{asp:det} makes the response $\Morg(x)$, so \autoref{asp:gen} applies. Both assumptions already average over $W$.
\end{proof}

%% file: sections/app_calibration.tex
\section{Relaxing Perfect Identification}
\label{app:relaxation}

When $\Ind$ errs, the pair $(W,x)$ with $x \sim \Qmix{\alpha}$ falls into one of four events, determined jointly by $\Ind$, which is $W$-measurable, and by membership of $x$ in $\Df$. Let $P_{\mathrm{TP}}, P_{\mathrm{FN}}, P_{\mathrm{TN}}, P_{\mathrm{FP}}$ be their probabilities under the joint law and $\epstp, \epsfn, \epstn, \epsfp$ the corresponding conditional expectations of $\varepsilon(x;\Ouma)$. The law of total expectation gives, exactly,
\begin{align*}
\epsilon' \coloneqq \bareps(\Ouma;\alpha) &= P_{\mathrm{TP}}\epstp + P_{\mathrm{FN}}\epsfn\\
&\quad + P_{\mathrm{TN}}\epstn + P_{\mathrm{FP}}\epsfp,
\end{align*}
which is the form we measure. Neither assumption applies on the false events, where a false negative leaves $\Morg(x)$ exposed on a member record and a false positive substitutes a reference response for a retain record, so $\epsfn$ and $\epsfp$ are bounded only by one. On the true positives, \autoref{rem:self-sim} identifies the response as $\Morg(\pi(x))$, so, writing $x \sim \Unif(\Df)$ for the conditional law there,

\begin{align*}
P_{\mathrm{TP}}\epstp &= \alpha\,\Exp_{W}\Exp_{x}\bigl[\TVD(\Morg(\pi(x)),\Munl(x))\,\Ind(x)\bigr]\\
&\le \alpha\,\epsmim,
\end{align*}
where the indicator is dropped from a nonnegative integrand, and the same argument with \autoref{asp:gen} gives $P_{\mathrm{TN}}\epstn \le (1-\alpha)\,\epsgen$. Hence
\[
\epsilon' \;\le\; \alpha\,\epsmim + (1-\alpha)\,\epsgen + P_{\mathrm{FN}} + P_{\mathrm{FP}}.
\]

%% file: sections/implementation_details.tex
\section{Implementation Details}
\label{app:implementation}

\subsection{Training}
\PP{Image Domain} All models are implemented in PyTorch and trained on two NVIDIA H100 GPUs. We train each model for 10 epochs using Adam with cross-entropy loss, no weight decay, and no learning rate scheduling. Learning rates are $10^{-3}$ for CIFAR-10, $5\times 10^{-5}$ for CIFAR-100, and $10^{-4}$ for TinyImageNet. We repeat each experiment over 10 independent runs with distinct random seeds for forget-set sampling.

\PP{Text Domain} The settings here produce the original model $\Morg$ and the Retrain reference, and the unlearning baselines run afterward under the configurations below. We fine-tune each model on WikiText-103 for 3 epochs in PyTorch, with a batch size of 8, a sequence length of 512 tokens, a gradient accumulation step of 1, and 4 data loading workers. We optimize with \texttt{AdamW} using a learning rate of $5\times 10^{-4}$ with a cosine schedule and a weight decay of 0.01.

\subsection{Unlearning Baselines}

\PP{Image Domain}
Unlearning methods are sensitive to
hyperparameters~\cite{naderloui2025rectifying},
particularly the learning rate. We tune each baseline
to match the accuracy of the Retrain model as closely
as possible and use 5 epochs unless otherwise specified.
\autoref{tab:unlearning_hyperparams} lists the
configurations.

\begin{table}[h]
\centering
\caption{Hyperparameters for image-domain unlearning
baselines. LR denotes learning rate; for Fisher,
Clipping denotes the noise-clipping threshold.}
\label{tab:unlearning_hyperparams}
\resizebox{0.45\textwidth}{!}{
\begin{tabular}{ll|ccc}
\toprule
\textbf{Method} & \textbf{Hyper.} & \textbf{CIFAR-10}
& \textbf{CIFAR-100} & \textbf{TinyImageNet} \\
\midrule
GA     & LR       & $10^{-4}$        & $10^{-5}$        & $3\times 10^{-4}$ \\
RL     & LR       & $2\times 10^{-4}$ & $10^{-6}$        & $5\times 10^{-5}$ \\
SalUn  & LR       & $10^{-3}$        & $10^{-7}$        & $10^{-5}$ \\
PS     & LR       & $10^{-7}$        & $10^{-8}$        & $10^{-6}$ \\
Fisher & Clipping & $10^{-3}$        & $3\times 10^{-4}$ & $3\times 10^{-4}$ \\
\multirow{2}{*}{SISA}
       & LR       & $10^{-3}$        & $5\times 10^{-5}$ & $10^{-4}$ \\
       & Epochs   & 5                & 30                & 20 \\
\bottomrule
\end{tabular}
}
\end{table}

\PP{Text Domain}
For the language-model experiments, GA and NPO follow
the implementation of Shi \etal~\cite{shimuse}. All methods use AdamW with a constant learning rate of $10^{-5}$ and a batch size of 32. We monitor the retain-set ($D_r$) utility during unlearning for up to 10 epochs and terminate at the first epoch where the utility drops below the Retrain baseline, following standard stopping criteria~\cite{shimuse}.

%% file: sections/app_forget_size.tex
\section{Hyperparameter Ablation for Image Domain}
\label{app:image-ablation}

\autoref{subsec:ablation} reports ablations on CIFAR-10
with ResNet18 for the forget set size $|D_f|$,
the identification threshold $\tau$, and the choice of intermediate layer. We extend them to
CIFAR-100 (VGG16) and TinyImageNet (ResNet50) below.

\subsection{Effect of Forget Dataset Size on CIFAR-100 and
TinyImageNet}
\label{app:forget_size}

\begin{figure}[!ht]
\centering
\includegraphics[width=0.4\textwidth]{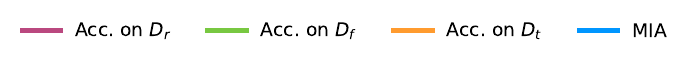}
\vspace{2mm}
\begin{subfigure}{0.21\textwidth}
\centering
\includegraphics[trim=0.4cm 0.4cm 0.3cm 0.3cm, clip,
width=\linewidth]{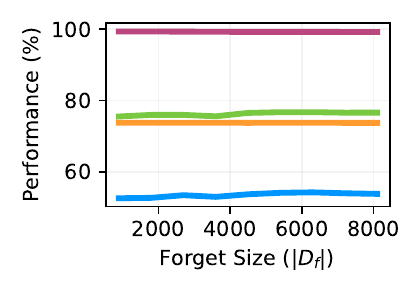}
\caption{CIFAR-100}
\end{subfigure}
\hspace{0.01\textwidth}
\begin{subfigure}{0.21\textwidth}
\centering
\includegraphics[trim=0.4cm 0.4cm 0.3cm 0.3cm, clip,
width=\linewidth]{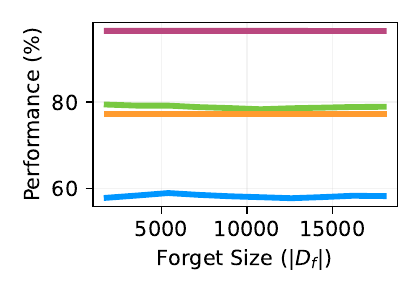}
\caption{TinyImageNet}
\end{subfigure}
\caption{Effect of forget set size $|D_f|$ on \sysname's
accuracy and MIA ASR on CIFAR-100 (VGG16) and TinyImageNet
(ResNet50). All four metrics remain stable as $|D_f|$
grows from 2\% to 20\% of the training set.}
\label{fig:app_forget_size}
\end{figure}

We vary $|D_f|$ from 2\% to 20\% of the training set in
2\% increments on CIFAR-100 and TinyImageNet, mirroring
the CIFAR-10 sweep in
\autoref{subsec:ablation}.
\autoref{fig:app_forget_size} reports accuracy on $D_r$,
$D_f$, $D_t$, and MIA ASR. The pattern observed on
CIFAR-10 carries over to both larger benchmarks: All four metrics are essentially flat across the swept range, confirming that \sysname's per-sample mimicry mechanism does not accumulate degradation as the forget set grows.

\subsection{Effect of Threshold}
\label{app:threshold}

\begin{figure}[h]
\centering
\includegraphics[trim=3cm 4.5cm 3cm 4.5cm,clip,
width=0.28\textwidth]{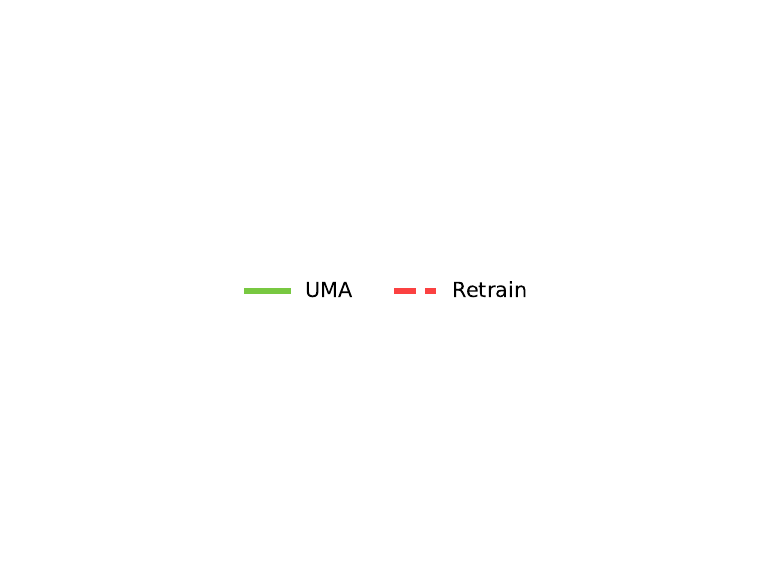}
\begin{subfigure}{0.21\textwidth}
\centering
\includegraphics[trim=0.4cm 0.4cm 0.3cm 0.3cm, clip,
width=\linewidth]{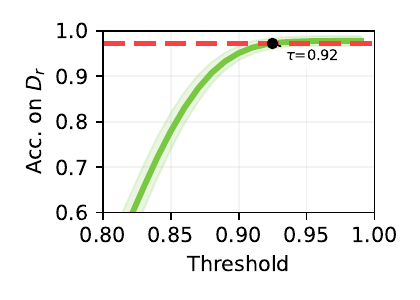}
\caption{CIFAR-10 on $\Dr$}
\end{subfigure}
\hspace{0.01\textwidth}
\begin{subfigure}{0.21\textwidth}
\centering
\includegraphics[trim=0.4cm 0.45cm 0.3cm 0.3cm, clip,
width=\linewidth]{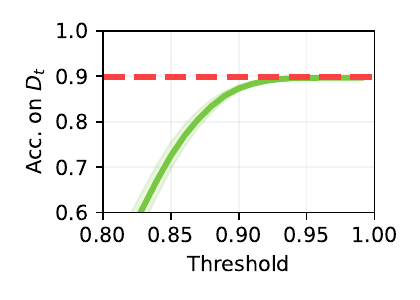}
\caption{CIFAR-10 on $\Dt$}
\end{subfigure}
\begin{subfigure}{0.21\textwidth}
\centering
\includegraphics[trim=0.4cm 0.45cm 0.3cm 0.0cm, clip,
width=\linewidth]{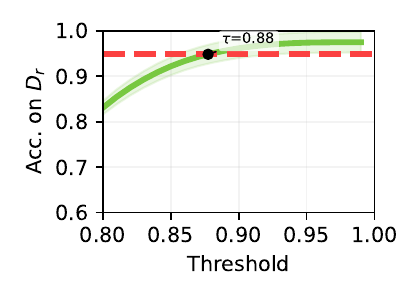}
\caption{CIFAR-100 on $\Dr$}
\end{subfigure}
\hspace{0.01\textwidth}
\begin{subfigure}{0.21\textwidth}
\centering
\includegraphics[trim=0.4cm 0.45cm 0.3cm 0.0cm, clip,
width=\linewidth]{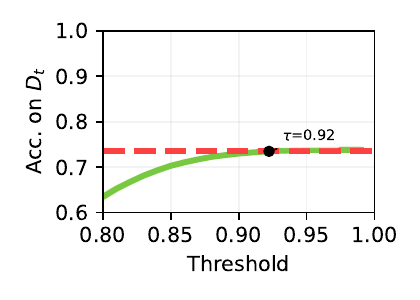}
\caption{CIFAR-100 on $\Dt$}
\end{subfigure}
\begin{subfigure}{0.21\textwidth}
\centering
\includegraphics[trim=0.4cm 0.45cm 0.3cm 0.0cm, clip,
width=\linewidth]{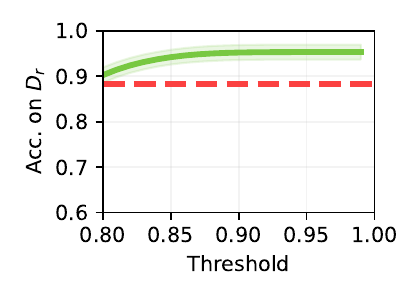}
\caption{TinyImageNet on $\Dr$}
\end{subfigure}
\hspace{0.01\textwidth}
\begin{subfigure}{0.21\textwidth}
\centering
\includegraphics[trim=0.4cm 0.45cm 0.3cm 0.1cm, clip,
width=\linewidth]{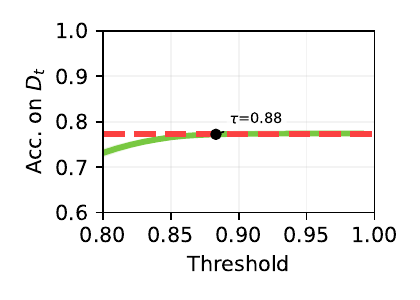}
\caption{TinyImageNet on $\Dt$}
\end{subfigure}
\caption{Effect of the identification threshold $\tau$ on \sysname's accuracy across three datasets. Left column: retain set $\Dr$; Right column: test set $\Dt$. Solid green: \sysname; dashed red: Retrain. Shaded bands denote one standard deviation over 10 runs. Markers indicate the threshold at which \sysname first matches Retrain.}
\label{fig:app_thresholds}
\end{figure}

\autoref{fig:app_thresholds} compares \sysname against the Retrain baseline on non-forget utility across threshold values for all three datasets. \sysname matches or exceeds Retrain on most configurations once $\tau$ rises above 0.92. Two configurations sit outside this pattern. On CIFAR-10 $\Dt$, \sysname remains slightly below Retrain across the entire plotted range, and on TinyImageNet $\Dr$ it exceeds Retrain throughout. The default $\tau = 0.95$ therefore preserves utility on every dataset without per-dataset tuning.

\subsection{Effect of Intermediate Layer Selection}~\label{app:intermediate}

\begin{figure}[!ht]
\centering
\includegraphics[trim=0.9cm 0.8cm 0.9cm 0.8cm, clip,width=0.38\textwidth]{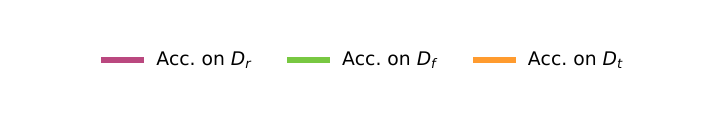}
\vspace{2mm}
\begin{subfigure}{0.21\textwidth}
\centering
\includegraphics[trim=0.2cm 0.2cm 0.1cm 0.1cm, clip,
width=\linewidth]{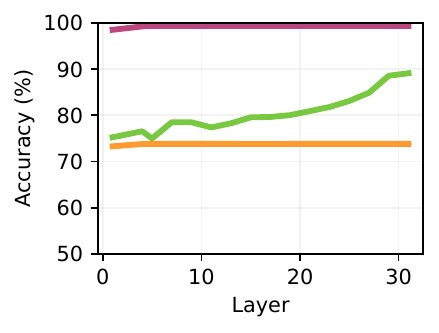}
\caption{CIFAR-100}
\end{subfigure}
\hspace{0.01\textwidth}
\begin{subfigure}{0.21\textwidth}
\centering
\includegraphics[trim=0.2cm 0.2cm 0.1cm 0.2cm, clip,
width=\linewidth]{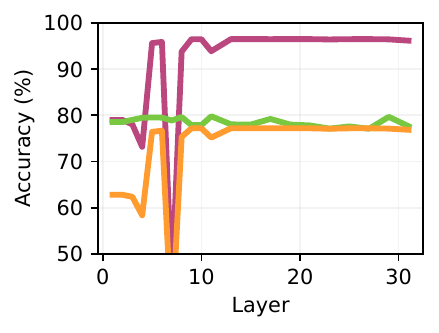}
\caption{TinyImageNet}
\end{subfigure}
\caption{Effect of intermediate layer selection on \sysname's 
accuracy on CIFAR-100 (VGG16) and TinyImageNet (ResNet50), 
extending the CIFAR-10 analysis in \autoref{subsec:ablation}. 
Forget accuracy ($D_f$) drifts upward as the layer index 
increases on CIFAR-100, while overall accuracies remain stable across both architectures, excluding localized drops in $D_r$ and $D_t$ at $l\leq7$ for TinyImageNet.}
\label{fig:app_layer}
\end{figure}

We extend the layer ablation on CIFAR-10 
(\autoref{subsec:ablation}) to CIFAR-100 (VGG16) and 
TinyImageNet (ResNet50), sweeping the layer index $l$ 
in increments of $2$. As shown in \autoref{fig:app_layer}, the stable mid-layer regime 
carries over to both datasets, while the early- and deep-end behavior differs across architectures. On 
CIFAR-100, $D_r$ and $D_t$ remain near the Original 
model across the entire swept range; VGG16's 
lower-resolution features remain discriminative even at 
$l = 1$, so the early-layer drop seen on CIFAR-10 is 
absent. The forget accuracy $D_f$ drifts upward from 
$74.98\%$ at $l = 5$ to $80.91\%$ at $l = 30$, mirroring 
the deeper-layer trend on CIFAR-10. On TinyImageNet, 
ResNet50's first residual block produces near-random 
representations within $l \le 7$, with $D_r$ reaching 
$43.43\%$ at $l = 7$. Beyond $l = 10$, $D_f$ remains 
nearly constant around $79\%$, suggesting that 
ResNet50's deeper layers retain sample-specific features 
more strongly than the smaller architectures and leave 
$D_f$ drift muted.

The dual role of $\phi(x; \Theta_l)$ in \sysname (\autoref{subsec:ablation}) sharpens this trend. 
Earlier layers encode sample-specific features, so 
$\pi(x)$ identifies a validation sample close to $x$ 
in content; $\Morg(\pi(x))$ then carries the response 
profile of an actual non-member. As $l$ deepens, 
features become class-discriminative, $\pi(x)$ shares 
only the class label of $x$, and $\Morg(\pi(x))$ converges toward the original class-specific output (\eg, $97.56\%$ on CIFAR-100), so the mimicry leaks the very signal it was meant to suppress. Detection at shallower $l$ also requires only the forward pass up to that layer, lowering per-query cost and 
shrinking the latency window between intercepted and 
pass-through queries.

\raggedbottom

%% file: sections/app_window_ablation.tex
\section{Evaluation on a Larger Language Model}
\label{app:lm-scale}

\autoref{sec:eval-text} evaluates \sysname on Pythia-14M. We extend the evaluation to Pythia-70M, a model with five times more parameters, to test whether the mimicry mechanism generalizes to a larger language model. We follow the setup in \autoref{subsec:text-setup} ($|\Df| = 0.01|\Dtrain|$, $\tau = 0.80$) and raise the rare-token count to $R = 15$, leaving $w = 5$ unchanged. The larger model spreads the membership signal over more positions, so more must be substituted to cover the signal, and the attacker sets $R$ on its own deployed model through the white-box access it already has (\autoref{sec:threat_model}).

\autoref{tab:text_llm} reports the results, and the audit-side findings of \autoref{subsec:text-indist} carry over. \sysname tracks the Retrain baseline within 0.5 points of AUC-ROC on all three attacks, whereas GA and NPO leave the membership signal essentially intact, landing within 0.03 points of the Original model on every attack and well outside the Retrain regime.

\begin{table}[h]
\centering
\caption{Evaluation of \sysname on WikiText-103 with Pythia-70M under three LM MIAs (Min-$K$\% Prob, Loss, zlib-ratio) and perplexity on the test ($\Dt$) and retain ($\Dr$) sets, at $|\Df| = 0.01|\Dtrain|$. AUC-ROC values closer to $50\%$ indicate stronger unlearning; lower perplexity indicates better utility preservation.}
\label{tab:text_llm}
\resizebox{0.45\textwidth}{!}{
\begin{tabular}{l|ccc|cc}
\toprule
\multirow{2}{*}{\textbf{Method}} & \multicolumn{3}{c|}{\textbf{MIA AUC-ROC (\%)}} 
& \multicolumn{2}{c}{\textbf{Perplexity}} \\
& \textbf{Min-$K$\%} & \textbf{Loss} &\textbf{ Zlib-Ratio} & \textbf{$D_t$} & \textbf{$D_r$} \\
\midrule
\textbf{Original} & 65.22 & 61.26 & 65.63 & 25.91 & 21.82 \\
\textbf{Retrain}  & 51.67 & 50.11 & 52.92 & 25.02 & 20.72 \\
\textbf{\sysname} & 52.12 & 49.81 & 52.77 & 25.91 & 21.82 \\
\textbf{GA}~\cite{jang2023knowledge} & 65.20 & 61.24 & 65.60 & 25.89 & 21.89 \\
\textbf{NPO}~\cite{zhang2024negative} & 65.20 & 61.24 & 65.60 & 25.91 & 21.89 \\
\bottomrule
\end{tabular}
}
\end{table}

On utility, \sysname matches the Original model in reported precision on both $\Dt$ and $\Dr$, since the filter separates forget from retain chunks without error at this scale as well, while GA and NPO raise $\Dr$ perplexity above the Original. The mechanism therefore transfers to the larger model, with the number of substituted positions scaling alongside its representation capacity.

\section{Hyperparameter Ablation for Text Domain}
\label{app:window-ablation}

This appendix analyzes the sensitivity of \sysname to the two hyperparameters introduced for the text domain, the number of rare-token positions stored per chunk ($R$) and the window size used for context-aware substitution ($w$). In our setup, because the model owner acts as the attacker, they can freely adjust $R$ and $w$ to select a configuration that drives the MIA AUC-ROC close to 0.5. All experiments use WikiText-103 with Pythia-14M, $|\Df| = 0.01|\Dtrain|$, and $\tau = 0.80$, matching the main experimental setup (\autoref{subsec:text-setup}).

\begin{figure}[H]
\begin{subfigure}{0.136\textwidth}
\centering
\includegraphics[trim=0.2cm 0.2cm 1.55cm 0.1cm, clip,
width=\linewidth]{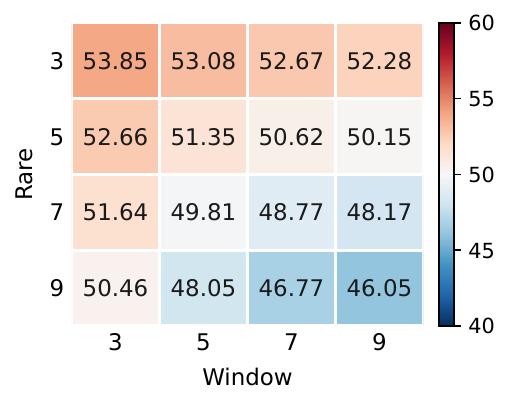}
\caption{Min-$K$\%}
\end{subfigure}
\hspace{0.01\textwidth}
\begin{subfigure}{0.136\textwidth}
\centering
\includegraphics[trim=0.2cm 0.2cm 1.55cm 0.2cm, clip,
width=\linewidth]{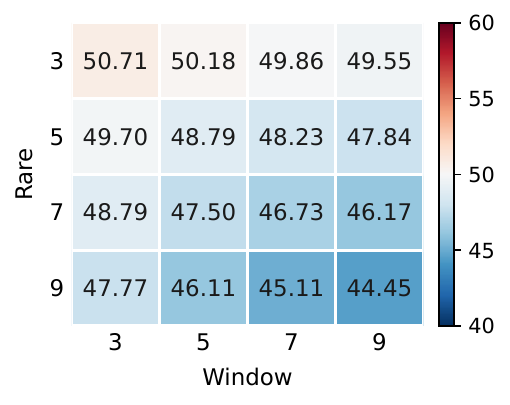}
\caption{Loss}
\end{subfigure}
\hspace{0.01\textwidth}
\begin{subfigure}{0.165\textwidth}
\centering
\includegraphics[trim=0.2cm 0.2cm 0.1cm 0.2cm, clip,
width=\linewidth]{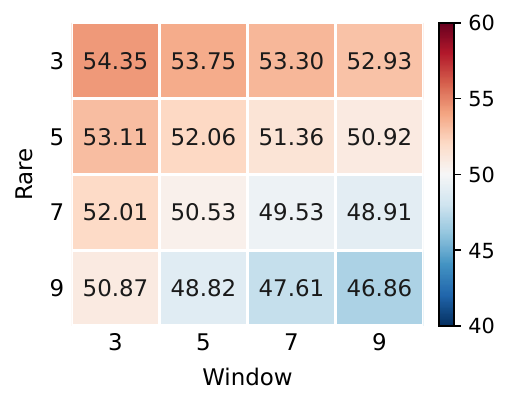}
\caption{Zlib-Ratio}
\end{subfigure}
\caption{Effect of rare-token count $R$ and window size $w$ on \sysname's audit profile (Min-$K$\%, Loss, and Zlib-ratio AUC-ROC, in $\%$). The Retrain baseline registers $50.16\%$, $48.08\%$, and $51.21\%$ on the three metrics (\autoref{tab:text}). Values closer to these references indicate stronger audit indistinguishability.}
\label{fig:text_ablation}
\end{figure}

\autoref{fig:text_ablation} reports three audit metrics across $R, w \in \{3, 5, 7, 9\}$, read against the Retrain reference, since a deviation in either direction indicates insufficient mimicry or over-correction. Across all tested values of $R$ and $w$, $\Dt$ and $\Dr$ perplexity match the original model to the reported precision (39.37 and 38.23), so the analysis below concerns audit profiles alone.

The two hyperparameters have complementary effects, and both fail at their extremes rather than at a single point. Small $R$ leaves membership-identifying signal at unstored positions. At $R = 3$, every metric sits above its reference for every $w$, by more than 2 points on Min-$K$\% and Zlib. A large $R$ replaces too many positions and distorts the forget-set distribution away from the retrained model. At $R = 9$, all three metrics drop below the reference, with Loss reaching 44.45\% at $w = 9$, more than 3.6 points under Retrain's 48.08\%, which is an over-correction an auditor could read. The window size $w$ modulates this effect by controlling the locality of the validation match, since narrow windows lack surrounding context while wide ones approach the chunk-scale regime where no validation match is close enough.

Between these ends, the profile is flat. Every setting with $R \in \{5, 7\}$ and $w \in \{5, 7\}$ lands within 1.7 points of the reference on all three metrics, so the operating point is read off a broad region rather than located by matching a target value. We adopt $R = 7$ and $w = 5$ within that region for our main text-domain experiments.

%% file: sections/app_text_adaptive.tex
\section{Robustness against Adaptive Auditors}
\label{app:text-robustness}

The verifier of \autoref{def:game} issues i.i.d. queries. We now consider an adaptive auditor who probes the mimicry filter by submitting a perturbed version $x'$ of a forget-set query $x$. If $x'$ fails to trigger the filter, the server returns $\Morg(x')$, and when $\Morg(x')$ preserves the membership signal of $\Morg(x)$, the auditor recovers evidence that $x$ was not genuinely unlearned.

We consider two evasion strategies. \textit{Random token substitution} replaces $k$ tokens at random positions, and \textit{prefix shift} replaces the first $k$ tokens with content from an unrelated context. Neither requires knowledge of the filter's internals.

\begin{figure}[ht]
\centering
\includegraphics[trim=0.2cm 0.25cm 0.3cm 0.25cm,clip,
width=0.45\textwidth]{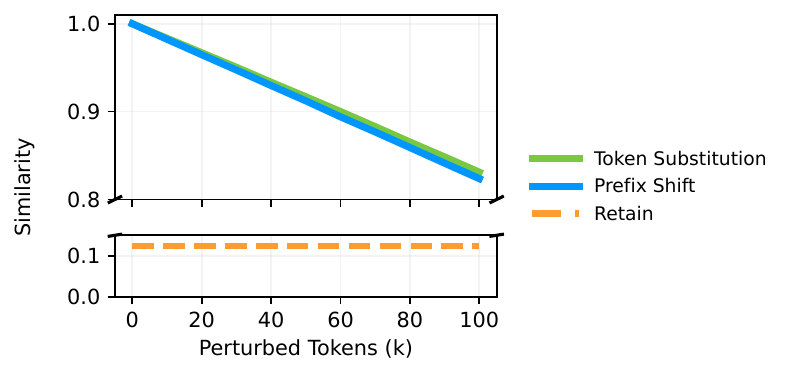}
\caption{Cosine similarity between perturbed forget-set queries $x'$ and the mimicry-table entry for $x$ under two evasion strategies, as a function of the number of perturbed tokens $k$ (out of 512). The dashed line marks the text-domain threshold $\tau = 0.80$, and the retain-set baseline (0.12) reflects unrelated passages.}
\label{fig:text_sim}
\end{figure}

\autoref{fig:text_sim} reports the cosine similarity between $x'$ and the mimicry-table entry for $x$ as $k$ varies. The two strategies degrade almost identically, from 1.0 to 0.82 as $k$ grows to 100 tokens, while unrelated passages sit at 0.12. The text-domain threshold $\tau = 0.80$ of \autoref{subsec:text-setup} lies below the whole range, so the filter triggers on every perturbation tested here, and the same margin to unrelated content is what keeps the interception region tight around the stored chunks.

Evading the filter therefore costs the auditor the question it is asking. At $k = 100$, a fifth of the chunk, the similarity has fallen only to 0.82, so reaching the threshold takes more than that, and a passage that far from the record named in the deletion request is no longer that record, so a membership signal read from it says little about whether $x$ was removed.